\documentclass[a4paper,11pt,openany]{article}
\usepackage{geometry}
\usepackage{setspace}
\usepackage{booktabs}   
\usepackage{tabularx}   
\usepackage{caption}
\usepackage{multirow}   
\usepackage[utf8]{inputenc}
\usepackage[T1]{fontenc}
\usepackage[english]{babel}
\usepackage{amsmath, amssymb, amsthm}
\usepackage{dsfont}
\usepackage{enumerate}
\usepackage{graphicx}
\usepackage{subfigure}
\usepackage{pgfplots}
\usepackage{tikz}
\usepackage{fancyhdr}
\usepackage{eurosym}

\usepackage[section]{placeins}
\usepackage{chngcntr}
\usepackage[hidelinks]{hyperref}
\usepackage{appendix}
\usepackage{algorithm}
\usepackage{algpseudocode}
\usepackage{float}
\usepackage{adjustbox}
\usepackage[flushleft]{threeparttable}
\usepackage[round]{natbib}

\usetikzlibrary{arrows}
\usepgfplotslibrary{groupplots}

\usepackage{authblk}

\title{\textbf{Risk Budget Allocation: Does the Risk Metric Matter?}}

\author[1]{Caterina Pastorino\thanks{Email: \href{mailto:c.pastorino@campus.unimib.it}{\texttt{c.pastorino@campus.unimib.it}}}}
\author[2]{Pierpaolo Uberti\thanks{Email: \href{mailto:pierpaolo.uberti@unimib.it}{\texttt{pierpaolo.uberti@unimib.it}}}}

\affil[1]{Department of Economics, Management and Statistics, University of Milano-Bicocca, Milan, Italy}
\affil[2]{Department of Statistics and Quantitative Methods, University of Milano-Bicocca, Milan, Italy}

\begin{document}
	
	\maketitle
	\thispagestyle{empty} 

	\begin{abstract}
\noindent Given a reference risk measure, risk budgeting allocates exposures so that each asset contributes a predetermined amount to total portfolio risk. This allocation rule has become very popular among academics and practitioners alike due to its numerical stability and consistent out-of-sample performance. In this paper, we study risk budgeting portfolios under different risk measures-Standard Deviation ($\text{STD}$), Value-at-Risk ($\text{VaR}_{95}$, $\text{VaR}_{99}$), Expected Shortfall ($\text{ES}_{95}$, $\text{ES}_{99}$), and Expectiles ($\text{EXP}$)-to determine whether its key properties depend on the reference risk measure or are intrinsic to the allocation rule. First, we show that allocation stability is an intrinsic property of the allocation paradigm and does not depend on the choice of the reference risk measure. Second, we show that portfolio composition is only marginally dependent on the choice of risk measure. Finally, through an out-of-sample experiment, we show that the allocation differences resulting from the choice of risk the measure, which may appear relevant in-sample, lead to statistically non-distinguishable out-of-sample performance. Overall, our results highlight that in risk budgeting allocations, the outcomes depend only marginally, if at all, on the choice of the reference risk measure.

\bigskip
\vspace{0.4cm}
	\end{abstract}
\clearpage	
	\section*{Introduction}\label{intro}
	
The seminal paper by \cite{markowitz1952modern} is unanimously considered the starting point of modern portfolio theory. It initiated a vast body of research proposing numerous alternative approaches for determining the optimal portfolio composition in terms of asset weights. The vast majority of these methods select allocations by solving an optimization problem, most commonly by defining a risk measure and optimizing the portfolio under a set of given constraints. Notable developments include the mean-absolute deviation model, which linearizes the objective function avoiding full covariance matrix estimation, see  \cite{konno1991mean} and \cite{moon2011robust}; Value-at-Risk $(VaR)$ optimization method, see \cite{gaivoronski2005value}, which embeds smoothing algorithms that enable accurate and computationally efficient portfolio selection; Expected Shortfall $(ES)$ optimization, which offers a linear programming formulation to handle asymmetric downside risk, see \cite{rockafellar2000optimization} and \cite{krokhmal2002portfolio}. In a similar direction, specialized optimization formulations address asset allocation subject to drawdown risk measures, see \cite{chekhlov2005drawdown}.

Despite its intuitive appeal, optimization-based techniques suffer from well-known drawbacks and shortcomings that often lead to poor out-of-sample performance.  Consequently, a broad body of literature highlights the structural limitations of classical asset allocation models under parameter uncertainty and model misspecification, see i.e. \cite{kallberg1984mis}.    In practice, mean-variance optimizers act as "error maximizers": they over-allocate capital to assets with high estimated returns and low estimated variances, see \cite{michaud1989markowitz}. 
As demonstrated by \cite{best1991sensitivity} and \cite{chopra1993effect}, infinitesimal variations in parameter estimates, especially expected returns, induce severe instability in optimal weights.  From an operational standpoint, this numerical instability leads to excessive portfolio turnover, incurring substantial transaction costs that erode out-of-sample performance.

To address these limitations, a stream of empirical research has focused on model-free allocation rules capable of outperforming optimization-based models out-of-sample.
Beginning with early observations by \cite{jobson1981putting} and famously demonstrated empirically by \cite{demiguel2009optimal}, naive equal weighting frequently matches or outperforms complex optimization strategies out-of-sample. These findings support the idea that out-of-sample returns noise regularly offsets the theoretical gains promised by complex optimization techniques. A result consistently confirmed in recent empirical studies; see, among others, \cite{malladi2017equal, gelmini2024equally, yuan2024naive}.

Other proposals have targeted the weaknesses of the Markowitz model seeking to enhance out-of-sample performance through various techniques. Prominent approaches include Bayesian methods, see \cite{frost1986empirical}; covariance matrix shrinkage estimators, see \cite{ledoit2003improved}; robust optimization techniques, see \cite{kim2014recent} and \cite{rosadi2020robust}; norm-constrained LASSO penalties as in \cite{brodie2009sparse}; clustering approaches such as hierarchical risk parity, which avoid covariance matrix inversion, see \cite{lopez2016building}.

A further line of research focuses on the role of diversification, proposing allocation rules that rely on a measure of diversification rather than the minimization of a risk measure. 
Notable methodologies include maximizing the diversification ratio \cite{choueifaty2008towards}, enhancing the effective number of independent risk factors \cite{meucci2009managing}, and employing entropy-based metrics \cite{yu2014diversified}. A comprehensive review of the vast literature on portfolio diversification measures is provided by \cite{koumou2020diversification}.
 
The 2008 global financial crisis exposed the limitations of classical optimization-based models in delivering consistent performance. This environment spurred the introduction of a new class of allocation models based on a fundamental paradigm shift: allocating risk rather than wealth. Early proposals date back to \cite{qian2005risk},  \cite{maillard2010properties} and \cite{roncalli2013risk}, introducing the Equal Risk Contribution (ERC) portfolio, in which each asset contributes equally to the total portfolio risk. 
An immediate and natural generalization of this framework is the risk budgeting portfolio, where the investor specifies target risk exposures for each asset. A defining feature of risk allocation is the requirement to compute risk contributions relative to a reference risk measure. From a mathematical perspective, this problem is non-trivial and has stimulated an extensive body of highly specialized literature, with individual studies focusing on specific risk measures. In particular, Value-at-Risk is addressed by \cite{rau2004value,gourieroux2000sensitivity,hallerbach1999decomposing,tasche1999risk}, while key contributions to Expected Shortfall have been made by \cite{mausser2018long,tasche2007euler,roncalli2013risk,Costa2023risk}. Furthermore, Mean Absolute Deviation is investigated by \cite{ararat2024mad}, and research on Expectiles has been expanded by \cite{bellini2021risk}. Extending this literature, \cite{pesenti2025risk} have recently introduced a notion of dynamic risk contributions that generalizes the classical formulation.


This paper examines the specific role of the reference risk measure in risk budgeting. We focus on several widely used risk measures: Standard Deviation ($STD$), Value-at-Risk ($VaR_{95}$, $VaR_{99}$), Expected Shortfall ($ES_{95}$, $ES_{99}$), and Expectiles ($EXP$). 
The empirical analysis is conducted across five equity datasets, yielding several key insights. First, allocation stability, one of the primary advantages of risk budgeting, appears to be independent of the choice of reference risk measure. This supports the idea that allocation stability is an intrinsic feature of the risk budgeting framework itself. Second, we compare the allocations obtained under different risk measures. While one might intuitively expect portfolios to differ substantially across distinct risk specifications, our empirical findings show that these differences are negligible. Portfolio compositions across alternative risk measures are qualitatively very similar. Indeed, different risk measures tend to order assets similarly in terms of risk and,
risk budgeting allocations overweights less risky assets while underweighting riskier ones, 
resulting very similar portfolios. This occurs because the allocation rule relies
primarily on relative risk rankings rather than absolute risk levels. From a practical perspective, an investor must decide whether two portfolios are meaningfully distinct by evaluating their exposure differences and determining if rebalancing is warranted. Therefore, the last experiment shows that variations in allocation driven by the choice of the risk measure lead to no statistically significant differences in out-of-sample performance. 

Building on these foundations, this paper proposes a systematic comparison among different risk measures metrics within a risk budgeting framework.
The remainder of this paper is organized as follows. Section \ref{lit} reviews the axiomatic foundations, regulatory framework, and comparative literature supporting the choice of candidate risk measures. 
Section \ref{sec2} details the problem statement, risk contribution formulations, and dataset specifications. 
  Section~\ref{emp} develops the empirical analysis under descriptive and forecasting contexts, respectively.  
Finally, Section~\ref{conclusion} summarizes our main findings and concludes the paper. Additional empirical findings for different databases are reported in Appendix~\ref{appendix3}.

\section{Theoretical and Regulatory Framework on Risk Measures}\label{lit}
Building on the shift toward risk allocation emphasized in the Introduction, the mathematical decomposition of portfolio risk depends directly on the functional properties of the chosen metric. Selecting the appropriate risk measure is therefore a critical decision for both academics and practitioners. Consequently, an extensive body of literature has focused on formalizing the desirable properties that a "good" risk measure should satisfy. From an operational perspective, market participants particularly value metrics that balance analytical rigor with straightforward implementation and intuitive interpretation.

To establish a rigorous mathematical foundation, \cite{artzner1999coherent} introduced the axiomatic framework of \textit{coherent risk measures}. Under their canonical definition, a risk measure is defined as coherent if it satisfies four core properties: monotonicity, translation invariance, positive homogeneity, and subadditivity. Subadditivity is particularly important for portfolio theory and risk management, as it formally guarantees that portfolio diversification cannot increase total risk exposure. Following this seminal contribution,  a vast literature emerged to refine and extend the axiomatic structure (see \cite{delbaen2002coherent}, \cite{follmer2004stochastic}). Key developments include: downside risk metrics, see \cite{sortino1991downside}; convex risk measures that relax positive homogeneity to account for liquidity effects and market impact, see \cite{follmer2002convex}, \cite{frittelli2002putting}; spectral risk measures incorporating investor risk-aversion profiles, see \cite{acerbi2002spectral}; generalized deviation measures, see \cite{rockafellar2006generalized}; dynamic risk measures designed for multi-period settings, see \cite{riedel2004dynamic} and \cite{acciaio2011dynamic}. 

Alongside theoretical developments, regulatory frameworks have heavily influenced the adoption of specific risk metrics. Under the 1996 Market Risk Amendment to the Basel I Accord (codified in Basel II), the Basel Committee on Banking Supervision (BCBS) established $VaR$ as the standard metric for market risk capital requirements, see \cite{bcbs1996amendment}.  Despite its conceptual simplicity and computational ease, $VaR$  faces severe theoretical and practical criticisms: it fails to capture tail-loss magnitude and violates the subadditivity property. Because subadditivity is non-guaranteed, portfolio aggregation under $VaR$ can artificially inflate estimated risk rather than reward diversification, see, e.g., \cite{acerbi2002coherence, yamai2005value}. To remedy these deficiencies, the \cite{bcbs2013fundamental} transitioned from $VaR$ to $ES$ within the Fundamental Review of the Trading Book under Basel III . 
However, the adoption of  $ES$ entails new statistical challenges.
As pointed out by \cite{gneiting2011making}, this metric fails the
elicitability criterion deemed essential to backtesting. To address the trade-off between coherence and backtestability, other studies have proposed Expectiles as coherent and elicitable alternatives to  $ES$, see \cite{bellini2014generalized, ziegel2016coherence}.

A broad comparative literature examines the theoretical, statistical and, empirical properties of alternative risk metrics. A comprehensive overview and comparison of the mathematical characteristics of Variance, VaR, ES, and Expectiles is provided from both academic and practitioner perspectives in \cite{tasche2013best}.
    Within a regulatory framework, the statistical estimation and aggregation dynamics of these measures are systematically evaluated in \cite{embrechts2014statistics}. Focusing on market risk compliance, the regulatory precision achievable under VaR, ES, and Expectiles is thoroughly investigated by \cite{chen2018exactitude}.
While the performance of these metrics is compared across distinct models in \cite{zaevski2023basel}.

Overall, these theoretical and regulatory perspectives highlight how critical the choice of risk metric is for portfolio risk allocation. Accordingly, Section \ref{sec2} provides the mathematical formulation of risk budgeting and presents the risk contributions for each candidate metric. 

	\section{Problem Statement}\label{sec2}

As highlighted above, risk budgeting focuses on the risk contribution of each individual asset rather than solely on the aggregate risk of the portfolio. Consequently, it relies on a rigorous mathematical framework to decompose total portfolio risk into asset-wise risk contributions. 
Consider an investment universe consisting of $N$ risky assets. Let $\mathbf{x} = (x_1, \dots, x_N)' \in \mathbb{R}^N$ denote the vector of portfolio weights belonging to the unit simplex $S := \{\mathbf{x} \in \mathbb{R}^N : \sum_{i=1}^N x_i = 1, x_i \ge 0\}$. In financial terms, constraining portfolio weights to $S$ enforces a long-only, fully invested asset allocation scheme.  Let $\mathbf{R} = (R_1, \dots, R_N)'$ represent the random vector of asset returns, and let $R(\mathbf{x}) = \mathbf{x}'\mathbf{R}$ denote the portfolio return. We define portfolio loss as $L(\mathbf{x}) = -R(\mathbf{x}) = -\mathbf{x}'\mathbf{R}$. Let $\rho(\mathbf{x})$ be a positively homogeneous and differentiable risk measure. By Euler's homogeneous function theorem, the total portfolio risk can be decomposed as $\rho(\mathbf{x}) = \sum_{i=1}^N x_i \frac{\partial \rho(\mathbf{x})}{\partial x_i} = \sum_{i=1}^N RC_i^\rho(\mathbf{x})$, where $RC_i^\rho(\mathbf{x}) = x_i \frac{\partial \rho(\mathbf{x})}{\partial x_i}$ denotes the risk contribution of asset $i$.

The general risk budgeting portfolio is defined by the following non-linear system:
\begin{equation}
	\frac{RC_i^\rho(\mathbf{x}^*)}{\rho(\mathbf{x}^*)} = x_i^b,
\end{equation}
where $\mathbf{x}^* \in S$ is the risk budgeting portfolio solving the system, $x_i^b$ represents the target risk exposures on asset $i$.

Note that $\mathbf{x}^b=[ x_i^b]$ the vector containing the target risk exposure with respect to single asset belongs to the simplex $S$.
The risk budgeting formulation generalizes the Equal Risk Contribution (ERC) or risk parity strategy, which corresponds to the special case where $x_i^b = 1/N$ for all $i = 1, \dots, N$.


While \cite{maillard2010properties} provided the foundational principles of risk parity, the formal proof of existence and uniqueness of the risk parity portfolio under Standard Deviation was given by \cite{spinu2013algorithm}. General results of existence and uniqueness of risk budgeting portfolio in the simplex under different risk measure can be found in \cite{cetingoz2024risk}. 


Before delving into the empirical analysis, the following subsections outline the candidate risk metrics and describe the datasets.
\subsection{Risk Metrics and Risk Contributions}

Evaluating risk contributions $RC_i^\rho(\mathbf{x}) = x_i \frac{\partial \rho(\mathbf{x})}{\partial x_i}$ across alternative risk metrics requires deriving the partial derivatives of $\rho(\mathbf{x})$ with respect to each asset weight $x_i$. 
We list in the following the risk contribution of the considered risk measure.

 \begin{description}
	
	\item[\textit{Standard Deviation ($STD$):}] 
	Following \cite{maillard2010properties}, the risk contribution under $STD$ is given in closed form by:
\begin{equation}
	RC_i^{\textit{STD}}(\mathbf{x}) = \frac{x_i (V\mathbf{x})_i}{\sqrt{\mathbf{x}^\top V \mathbf{x}}},
\end{equation}
where $V$ is the covariance matrix of asset returns.
\item[\textit{Value-at-Risk ($VaR_\alpha$)}:]
The question of how to compute the partial derivatives in this case was independently tackled by several authors, see  \cite{roncalli2013risk}, \cite{rau2004value}, \cite{gourieroux2000sensitivity}, \cite{hallerbach1999decomposing}, \cite{tasche1999risk}. They observed that under certain smoothness assumptions,  the risk contribution under $VaR_\alpha$ at confidence level $\alpha \in (0,1)$ corresponds to the conditional expectation:
	
    \begin{equation}
	RC_i^{VaR}(\mathbf{x}) = x_i \, \mathbb{E}\left[-R_i \mid L(\mathbf{x}) = VaR_\alpha(\mathbf{x})\right].
\end{equation}
\item[\textit{Expected Shortfall ($ES_\alpha$)}:]
 As demonstrated by  \cite{tasche1999risk}, \cite{tasche2002expected}, \cite{roncalli2013risk}, the risk contribution under $ES_\alpha$ represents the expected loss contribution conditional on exceeding the $VaR_\alpha$ threshold:
    \begin{equation}
	RC_i^{ES}(\mathbf{x}) = x_i \, \mathbb{E}\left[-R_i \mid L(\mathbf{x}) \ge VaR_\alpha(\mathbf{x})\right].
\end{equation}
where $\alpha \in (0,1)$ is the confidence level.

\item[\textit{Expectiles ($EXP $):}] 
For a specified asymmetry level $\tau \in (0.5, 1)$, the expectile of the portfolio loss $L(\mathbf{x})$, denoted by $e_\tau(\mathbf{x})$, is defined as the unique solution to an asymmetric least-squares minimization problem. As shown by \cite{bellini2021risk}, the risk contribution is expressed as:
\begin{equation}
	RC_i^{\text{EXP}}(\mathbf{x}) = x_i \, \frac{\tau \, \mathbb{E}\left[ -R_i \, \mathbf{1}_{\{L(\mathbf{x}) > e_\tau(\mathbf{x})\}} \right] + (1 - \tau) \, \mathbb{E}\left[ -R_i \, \mathbf{1}_{\{L(\mathbf{x}) \leq e_\tau(\mathbf{x})\}} \right]}{\tau \, \mathbb{P}\left(L(\mathbf{x}) > e_\tau(\mathbf{x})\right) + (1 - \tau) \, \mathbb{P}\left(L(\mathbf{x}) \leq e_\tau(\mathbf{x})\right)}.
\end{equation}
\end{description}

In our empirical analysis, $\text{EXP}$ is evaluated at the asymmetry level $\tau = 0.95$, while $\text{VaR}$ and $\text{ES}$ are evaluated at confidence levels $\alpha =0.95, 0.99$. The empirical computation of risk contributions is particularly challenging. As a detailed focus on estimation techniques lies outside the main scope of this paper, we rely on two standard implementation procedures established in the literature. First, a non-parametric kernel smoothing approach is implemented following \cite{gourieroux2000sensitivity, scaillet2004nonparametric, wand1994kernel}. This approach is implemented  for the computation of  $\text{VaR}$, $\text{ES}$ and $\text{EXP}$. While this non-parametric estimator is not linked to distributional assumptions, it is inherently sensitive to finite-sample tail noise and bandwidth specification (handled here via standard Silverman's rule-of-thumb). Since these discrete jumps in the extreme tails specifically affect $\text{VaR}$ and $\text{ES}$, we account for this effect by complementing our analysis with a parametric Gaussian estimator for both measures (see \cite{roncalli2013risk}).

\subsection{Data Description}\label{data}

The empirical investigation is conducted using extensive real market data. The dataset comprises daily asset return time series spanning from May 4, 2005, to May 13, 2026, across five major global equity investment universes as summarized in Table \ref{tabdata}.

\begin{table}[h!]
	\caption{Datasets used in the application. (Daily frequency, 05/2005--05/2026).}
	\label{tabdata}
	\centering
	\begin{tabularx}{\textwidth}{p{4.8cm} c X}
		\toprule
		Name & $N$ & Description \\
		\midrule
		S\&P 500 Sectors (S\&P) & 10 & US equity sector portfolios representing the primary GICS industry sectors. \\
		\addlinespace
		DAX 40 (DAX) & 17 & Major German blue-chip companies trading on the Frankfurt Stock Exchange. \\
		\addlinespace
		EURO STOXX 50 (ESX) & 42 & Eurozone blue-chip equities representing key industry sector leaders. \\
		\addlinespace
		FTSE 100 (FTSE) & 58 & Highly capitalized blue-chip equities listed on the London Stock Exchange. \\
		\addlinespace
		Nikkei 225 (NIKKEI) & 187 & Highly capitalized and liquid publicly traded Japanese companies across multiple sector industries. \\
		\bottomrule
	\end{tabularx}
\end{table}

The effective number of constituent stocks $N$ in each universe is smaller than the nominal one because the sample is strictly restricted to stocks that remained continuously quoted throughout the entire 21-year reference period. Additionally, non-trading days common to all index constituents (e.g., market holidays) are removed to prevent artificial zero-return clustering.

\section{Empirical Analysis}\label{emp}

The empirical analysis described below aims to investigate the role of the risk measure in risk budgeting asset allocation. To this end, we conduct empirical experiments within a standard rolling-window framework, where $w$ denotes the length of the estimation window and $N$ represents the number of assets in the investment universe. For each rolling period, the $w \times N$ matrix of historical returns is used to compute the allocation weights for each risk measure. 
To rigorously assess the robustness of our results, we replicate each experiment for $w=120, 240$. Furthermore, evaluating these experiments across multiple real-world datasets allows us to validate the results across various investment universe sizes, $N=10, 17, 42, 58, 187$ (see Section~\ref{data}). Given that the empirical findings remain qualitatively consistent across all investment index, for clarity and conciseness, the main text reports detailed results for the S\&P ($N=10$) and NIKKEI ($N=187$) datasets, representing the smallest and largest portfolio, respectively. Full empirical results for the remaining datasets (DAX, EURO STOXX 50, and FTSE) are provided in Appendices~\ref{appendixA}, respectively, for each experiment.
The empirical investigation is structured into four complementary applications. The first three focus on the risk parity framework ($x_i^b = 1/N$ for $i=1,\dots,N$), whereas the final application extends and replicates these experiments under a general risk budgeting framework.

First, Section~\ref{exp1} evaluates each reference risk measure individually to assess its numerical allocation stability over time. 

Second, Section~\ref{exp2} performs direct pairwise comparisons across risk measures to highlight key allocation similarities and structural divergences in portfolio weight assignments.

Third, Section~\ref{exp3} examines out-of-sample performance. Specifically, we construct zero-cost (long-short) arbitrage portfolios based on pairwise weight differences between allocation under alternative risk metrics and evaluate their one-day-ahead out-of-sample returns. This setup allows us to test whether eventual allocation discrepancies generate predictable economic value or merely reflect unrewarded noise.

Finally, Section~\ref{exp4} tests whether these results hold more generally beyond the $1/N$ baseline under randomized risk budget allocations. To this end, we perform 100 independent repetitions in which the target risk budget vector $\mathbf{x}^b$ is uniformly sampled from the simplex $\mathcal{S}$. This approach provides a clear and comprehensive picture of the specific role played by the risk measure in risk budgeting allocation.

\subsection{Numerical Stability}\label{exp1}

A key operational requirement of asset allocation strategies is weight stability over time, as excessive reallocation generates high transaction costs that erode out-of-sample performance (see \cite{demiguel2009optimal}). To address this concern, risk-based methods have gained prominence, with recent analytical results quantifying weight noise in hierarchical risk parity \cite{antonov2025}. Focusing on risk parity, temporal allocation stability is widely recognized as one of its main advantages (see, e.g., \cite{CESARONE2020}). However, whereas traditional risk parity has relied on $STD$ as the default risk measure, recent literature advocates for the use of tail-risk metrics. Consequently, this first experiment evaluates whether numerical allocation stability remains an intrinsic property of the risk parity framework regardless of the chosen risk metric $\rho$.

To quantify numerical stability between consecutive trading days $t$ and $t+1$, we compute the following metric:
\begin{equation}\label{eq:l1_metric}
	\ell_1 = \frac{1}{2} \|\mathbf{x}^{\rho}_{t+1}-\mathbf{x}^{\rho}_{t}\|_1 = \frac{1}{2} \sum_{i=1}^{N} |x_{i, t+1}^{\rho} - x_{i, t}^{\rho}|.
\end{equation}
By scaling the standard $L_1$-norm by $1/2$, the metric is bounded within the interval $[0, 1]$, where $\ell_1 = 0$ indicates perfect stability ($\mathbf{x}^{\rho}_{t+1} = \mathbf{x}^{\rho}_t$) and $\ell_1 = 1$ corresponds to a complete portfolio weight reallocation. Table \ref{tabl1_sp_nikkei} presents the empirical mean ($\text{Mean}$), standard deviation ($\text{Std}$), and maximum peak ($\text{Max}$) of $\ell_1$ across estimation windows $w =120, 240$ trading days and different risk metrics.

\begin{table}[htbp]
	\centering
	\begin{threeparttable}
		\caption{Risk parity allocation stability}
		\label{tabl1_sp_nikkei}
		\footnotesize
		\setlength{\tabcolsep}{4.5pt} 
		\begin{tabular}{ll cccccccccc}
			\toprule
			& & $STD$ & $VaR_{95}$ & $VaR_{95}^{P}$ & $VaR_{99}$ & $VaR_{99}^{P}$ & $ES_{95}$ & $ES_{95}^{P}$ & $ES_{99}$ & $ES_{99}^{P}$ & $EXP_{95}$ \\
			\midrule
			\multicolumn{12}{l}{\textbf{S\&P (N = 10)}} \\[3pt]
			$w = 120$ & Mean & 0.0032 & 0.0064 & 0.0039 & 0.0051 & 0.0036 & 0.0032 & 0.0036 & 0.0034 & 0.0035 & 0.0044 \\
			& Std & 0.0035 & 0.0167 & 0.0040 & 0.0201 & 0.0038 & 0.0085 & 0.0039 & 0.0171 & 0.0038 & 0.0075 \\
			& Max & 0.0520 & 0.2133 & 0.0544 & 0.3167 & 0.0537 & 0.0847 & 0.0539 & 0.3099 & 0.0535 & 0.0872 \\
			
			\addlinespace
			$w = 240$ & Mean & 0.0015 & 0.0038 & 0.0019 & 0.0026 & 0.0017 & 0.0015 & 0.0018 & 0.0016 & 0.0017 & 0.0021 \\
			& Std & 0.0020 & 0.0136 & 0.0022 & 0.0126 & 0.0021 & 0.0043 & 0.0022 & 0.0085 & 0.0021 & 0.0038 \\
			& Max & 0.0325 & 0.1812 & 0.0322 & 0.2656 & 0.0324 & 0.0601 & 0.0323 & 0.1638 & 0.0324 & 0.0468 \\
			
			\midrule
			\multicolumn{12}{l}{\textbf{NIKKEI (N = 187)}} \\[3pt]
			$w = 120$ & Mean & 0.0063 & 0.0161 & 0.0083 & 0.0179 & 0.0071 & 0.0073 & 0.0074 & 0.0083 & 0.0070 & 0.0100 \\
			& Std & 0.0069 & 0.0271 & 0.0082 & 0.0438 & 0.0076 & 0.0180 & 0.0078 & 0.0295 & 0.0075 & 0.0160 \\
			& Max & 0.1438 & 0.2281 & 0.1573 & 0.5614 & 0.1529 & 0.1982 & 0.1543 & 0.3597 & 0.1517 & 0.2013 \\
			
			\addlinespace
			$w = 240$ & Mean & 0.0027 & 0.0065 & 0.0036 & 0.0065 & 0.0030 & 0.0029 & 0.0031 & 0.0032 & 0.0029 & 0.0038 \\
			& Std & 0.0036 & 0.0138 & 0.0039 & 0.0236 & 0.0038 & 0.0081 & 0.0039 & 0.0160 & 0.0038 & 0.0067 \\
			& Max & 0.0856 & 0.1312 & 0.0922 & 0.2996 & 0.0882 & 0.0998 & 0.0893 & 0.2950 & 0.0876 & 0.0874 \\
			
			\bottomrule
		\end{tabular}
		\begin{tablenotes}
			\scriptsize
			\item This table presents summary statistics for portfolio allocation stability measured via the $\ell_1$ norm distance. Results are reported for S\&P and NIKKEI 225 datasets across rolling estimation windows of $w = 120$ and $w = 240$ days. $\text{VaR}^{\text{P}}$ and $\text{ES}^{\text{P}}$ denote parametric Gaussian estimates, while unscripted metrics ($\text{VaR}$, $\text{ES}$, $\text{EXP}$) represent historical non-parametric kernel estimates.
		\end{tablenotes}
	\end{threeparttable}
\end{table}
The empirical findings reported in Table \ref{tabl1_sp_nikkei} confirm that allocation stability is indeed an intrinsic feature of risk parity, regardless of the underlying risk measure $\rho$. Across all considered metrics, the average daily $\ell_1$ distance remains remarkably low and stable over time. Specifically, under $w=120$, average daily reallocation stays below $0.64\%$ for the S\&P ($N=10$) and below $1.79\%$ for the NIKKEI ($N=187$) across all risk metrics. This demonstrates that risk parity portfolios naturally dampen weight volatility across rebalancing dates, establishing that numerical stability is a structural property of the framework. Providing further support for this mechanism, the stability gain resulting from a longer estimation window is notably uniform across all risk measures when transitioning from the shortest to the longest window.  
Indeed, longer estimation windows yield greater stability across all risk measures.

\begin{figure}[h!]
	\centering
	\begin{minipage}{0.48\textwidth}
		\centering
		\includegraphics[width=\textwidth]{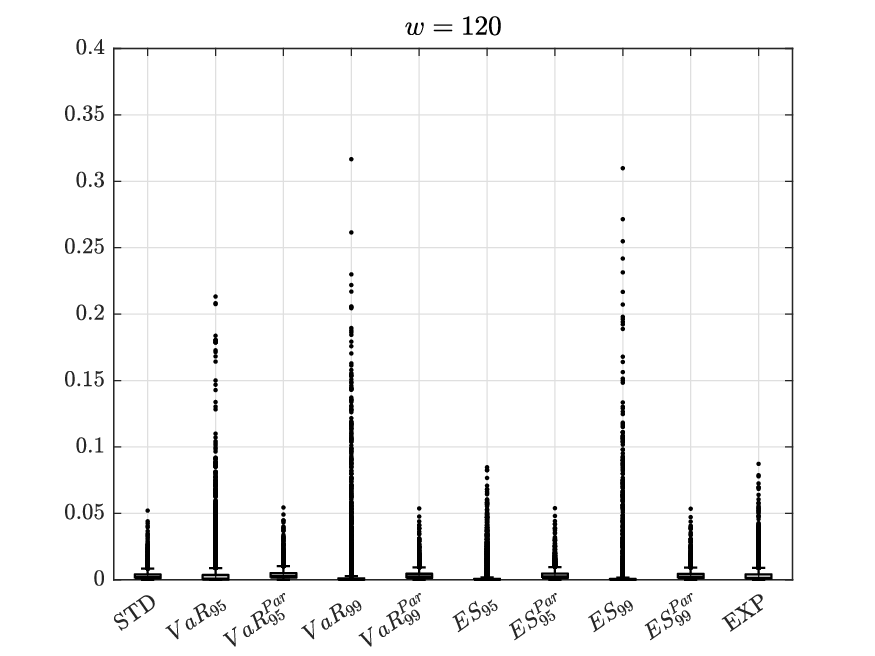}
	\end{minipage}%
	\hfill
	\begin{minipage}{0.48\textwidth}
		\centering
		\includegraphics[width=\textwidth]{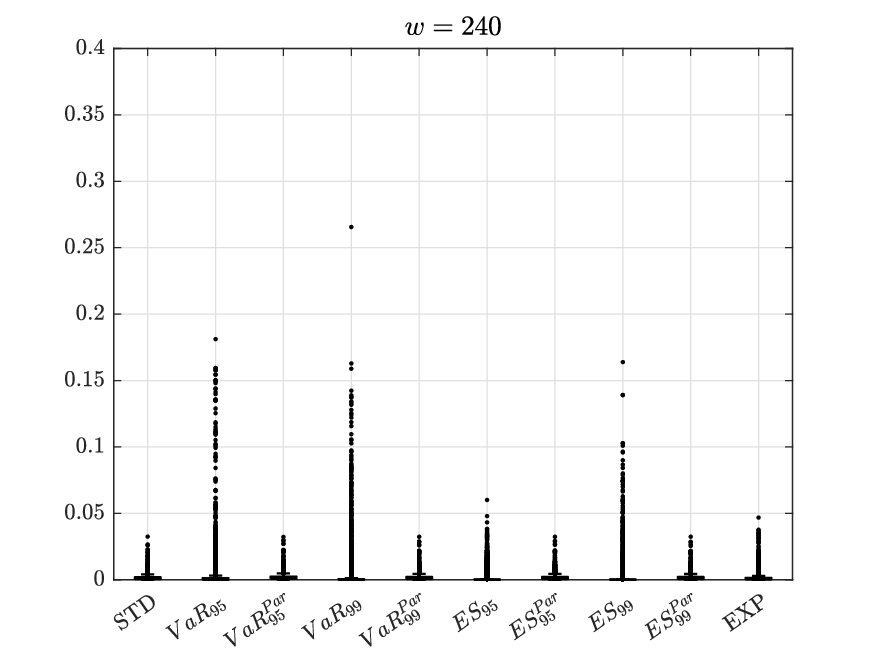}
	\end{minipage}
	\caption{Empirical distribution of daily $\ell_1$ stability metric across different risk measures for the S\&P dataset ($N=10$) under estimation windows $w=120$ (left) and $w=240$ (right).}
	\label{figl1sp}
\end{figure}
\begin{figure}[h!]
	\centering
	\begin{minipage}{0.48\textwidth}
		\centering
		\includegraphics[width=\textwidth]{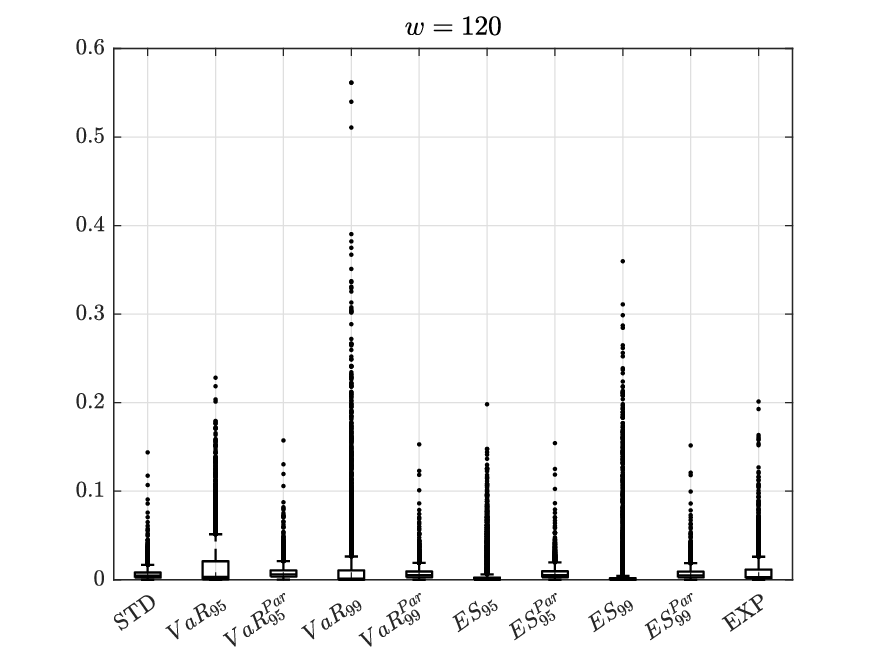}
	\end{minipage}%
	\hfill
	\begin{minipage}{0.48\textwidth}
		\centering
		\includegraphics[width=\textwidth]{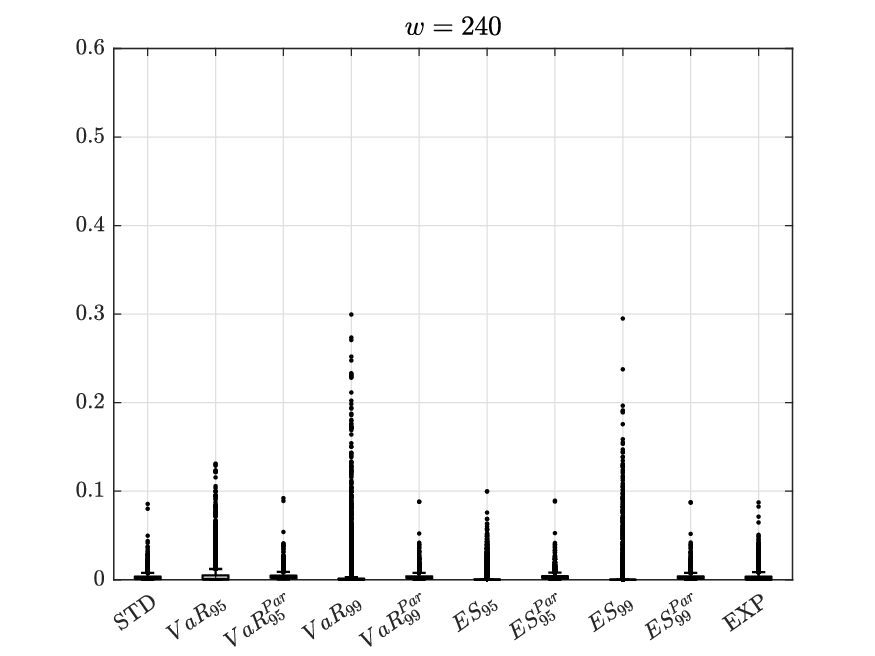}
	\end{minipage}
	\caption{Empirical distribution of daily $\ell_1$ stability metric across different risk measures for the NIKKEI dataset ($N=187$) under estimation windows $w=120$ (left) and $w=240$ (right).}
	\label{figl1nikkei}
\end{figure}

However, inspecting Figures \ref{figl1sp} and \ref{figl1nikkei} reveals a clear distinction in the distributions  $\ell_1$ for different risk metrics.

 While parametric specifications ($\text{VaR}^P$ and $\text{ES}^P$) and non-parametric Expectiles ($\text{EXP}_{95}$) show distributions tightly concentrated near zero, non-parametric quantiles, specifically $\text{VaR}_{95}$, $\text{VaR}_{99}$, and $\text{ES}_{99}$, exhibit localized $\ell_1$ spikes ($\text{Max}$). These extreme reallocation peaks are driven by empirical data scarcity in short rolling windows: in a 120-day estimation window, a $99\%$ tail threshold isolates a severely limited number of historical observations. When an extreme market shock enters or exits the window, localized kernel density estimates undergo sharp step-changes, inducing temporary jumps in marginal risk contributions (e.g., maximum daily $\ell_1$ shifts reaching $0.3167$ for $\text{VaR}_{99}$ on the S\&P and $0.5614$ on the NIKKEI). Extending the estimation window to $w=240$ trading days systematically mitigates this effect, halving the average $\ell_1$ distance across all metrics. 
With short windows, non-parametric estimation is highly sensitive to single observations, which induce discrete jumps. For $\text{ES}_{99}$ at $w=240$, while the mean aligns with the other metrics, the maximum diverges substantially, still exhibiting a pronounced discrete jump.
Crucially, expectation-based tail risk metrics effectively resolve this non-parametric sampling instability.  Expectiles ($\text{EXP}_{95}$) and Expected Shortfall ($\text{ES}_{95}$), which integrate across loss tails or apply smooth quadratic loss functions, preserve gradient smoothness and maintain controlled $\ell_1$ peaks (e.g., maximum peaks of $0.0847$ for $\text{ES}_{95}$ and $0.0872$ for $\text{EXP}_{95}$ on the S\&P under $w=120$).

In conclusion, numerical allocation stability is an inherent property of the risk parity framework across all risk metrics, provided that allocation noise is controlled. Building on these results, a natural next step is to examine whether this stability is preserved in a comparative analysis of the allocations generated by different risk measures. This question is explored in the next experiment. 

\subsection{Pairwise Allocation Stability}\label{exp2}

Building on the findings of the first experiment, we now evaluate whether portfolio compositions remain consistent when comparing allocations across different risk measures. 

To provide a comprehensive assessment, we evaluate pairwise allocation dissimilarity along two complementary dimensions: cardinal discrepancy, which quantifies the physical reallocation of capital between weight vectors, and ordinal discrepancy, which assesses structural shifts in the relative order ranking of assets within the portfolio. Let $\alpha$ and $\beta$ denote two distinct risk measures, with $\mathbf{x}^\alpha$ and $\mathbf{x}^\beta$ representing their respective $N \times 1$ portfolio weight vectors.

To quantify weight discrepancies across risk measures, we employ the normalized $\ell_1$-norm distance, defined as:
\begin{equation}\label{eq:awd}
	\ell_1(\alpha,\beta) = \frac{1}{2} \sum_{i=1}^{N} |x^{\alpha}_i - x^{\beta}_i|.
\end{equation}
By scaling the standard $L_1$-norm by $1/2$, the metric is strictly bounded in $[0, 1]$ and avoids double counting offsetting capital shifts across fully invested allocations. Intuitively, $\ell_1 = 0$ indicates identical allocations, whereas $\ell_1 = 1$ represents completely disjoint portfolios. Financially, $\ell_1(\alpha,\beta)$ measures the fraction of total capital that must be reallocated to transform the portfolio generated under risk measure $\beta$ into the allocation obtained under risk measure $\alpha$.

While $\ell_1$-norm metrics capture capital movements, two allocations may exhibit minor weight variations yet yield substantially different asset hierarchies, or conversely, undergo significant weight shifts without altering asset ranks. To isolate structural ranking shifts, we define $r^{\alpha}_i$ and $r^{\beta}_i$ as the ordinal ranks assigned to asset $i$ when sorting weight vectors $\mathbf{x}^\alpha$ and $\mathbf{x}^\beta$ in ascending order, respectively. We evaluate ranking dissimilarity using two complementary ordinal metrics: the Kendall distance and the Footrule distance, see respectively \cite{kendall1938new} and \cite{diaconis1977spearman}.

The Kendall rank correlation coefficient, $\tau$, measures the relative agreement between asset pairs based on concordant and discordant orderings. To express this relationship as a normalized distance metric bounded in $[0,1]$, we define the Kendall distance as:
\begin{equation}\label{eq:kendall}
	d_K(\alpha,\beta) = \frac{1 - \tau}{2}.
\end{equation}
A value of $d_K = 0$ indicates perfectly identical asset rankings and $d_K = 1$ denotes completely inverted rankings. This metric directly measures the proportion of asset pairs whose relative order is reversed when switching from risk measure $\beta$ to $\alpha$. Consequently, $d_K$ captures the frequency of localized pairwise rank inversions, though it remains insensitive to the positional magnitude of the displacement.

Unlike the Kendall distance, which focuses solely on pairwise swaps regardless of rank distance, Spearman's Footrule distance quantifies the absolute magnitude of positional shifts across the entire hierarchy. 
\begin{equation}\label{eq:footrule}
	F_{\mathrm{norm}}(\alpha,\beta) = \frac{\displaystyle\sum_{i=1}^{N} |r^{\alpha}_i - r^{\beta}_i|}{\left\lfloor N^2/2 \right\rfloor},
\end{equation}
where $\lfloor N^2/2 \rfloor$ represents the maximum theoretical Footrule distance. 
 Strictly bounded in $[0,1]$, $F_{\mathrm{norm}}$ measures how far individual assets move up or down the portfolio hierarchy, penalizing large positional shifts more heavily than minor adjacent swaps.

All three metrics ($\ell_1$, $d_K$, and $F_{\text{norm}}$) are normalized to the $[0,1]$ interval, ensuring scale independence and allowing meaningful comparisons across portfolios of different sizes ($N$). Dynamically evaluated over the rolling estimation windows, Tables~\ref{tab_sp} and \ref{tab_nikkei} present the time-series average of each metric across the S\&P and NIKKEI datasets. For conciseness, pairwise evaluations in the main text are anchored against $\text{STD}$ and $\text{EXP}_{95}$, while the complete cross-comparison matrix among all tail metrics yields consistent conclusions. Complete analyses are provided in the Appendix \ref{appendixB}, fully confirming the findings documented below.

\begin{table}[htbp]
	\centering
	\begin{threeparttable}
		\caption{Portfolio allocation across alternative risk measures \\\textbf{S\&P ($N=10$)}}
		\label{tab_sp}
		
		\setlength{\tabcolsep}{4.5pt}
		\begin{tabular}{l ccc c ccc}
			\toprule
			& \multicolumn{3}{c}{\textbf{Panel A:} $w=120$} && \multicolumn{3}{c}{\textbf{Panel B:} $w=240$} \\
			
			Pairwise Comparison & $\ell_1$ & $d_K$ & $F_{\mathrm{norm}}$ && $\ell_1$ & $d_K$ & $F_{\mathrm{norm}}$ \\
			\midrule
			$\text{STD}$ -- $\text{VaR}_{95}^P$ & 0.0152 & 0.0474 & 0.0793 && 0.0102 & 0.0346 & 0.0589 \\
			$\text{STD}$ -- $\text{VaR}_{95}$   & 0.0604 & 0.1485 & 0.2232 && 0.0519 & 0.1243 & 0.1905 \\
			$\text{STD}$ -- $\text{VaR}_{99}^P$ & 0.0106 & 0.0336 & 0.0572 && 0.0071 & 0.0248 & 0.0430 \\
			$\text{STD}$ -- $\text{VaR}_{99}$   & 0.0718 & 0.1652 & 0.2500 && 0.0665 & 0.1523 & 0.2285 \\
			$\text{STD}$ -- $\text{ES}_{95}^P$  & 0.0120 & 0.0378 & 0.0641 && 0.0081 & 0.0279 & 0.0481 \\
			$\text{STD}$ -- $\text{ES}_{95}$    & 0.0403 & 0.1082 & 0.1679 && 0.0288 & 0.0889 & 0.1392 \\
			$\text{STD}$ -- $\text{ES}_{99}^P$  & 0.0092 & 0.0294 & 0.0503 && 0.0062 & 0.0218 & 0.0381 \\
			$\text{STD}$ -- $\text{ES}_{99}$    & 0.0690 & 0.1902 & 0.2783 && 0.0483 & 0.1504 & 0.2204 \\
			$\text{STD}$ -- $\text{EXP}_{95}$   & 0.0370 & 0.1010 & 0.1572 && 0.0271 & 0.0795 & 0.1249 \\
			\addlinespace
			$\text{EXP}_{95}$ -- $\text{VaR}_{95}^P$ & 0.0310 & 0.0823 & 0.1311 && 0.0244 & 0.0685 & 0.1098 \\
			$\text{EXP}_{95}$ -- $\text{ES}_{95}^P$  & 0.0318 & 0.0843 & 0.1338 && 0.0247 & 0.0703 & 0.1117 \\
			$\text{EXP}_{95}$ -- $\text{VaR}_{99}^P$ & 0.0322 & 0.0856 & 0.1357 && 0.0249 & 0.0711 & 0.1125 \\
			$\text{EXP}_{95}$ -- $\text{ES}_{99}^P$  & 0.0327 & 0.0869 & 0.1374 && 0.0251 & 0.0717 & 0.1133 \\
			$\text{EXP}_{95}$ -- $\text{ES}_{95}$    & 0.0260 & 0.0666 & 0.1076 && 0.0188 & 0.0534 & 0.0874 \\
			$\text{EXP}_{95}$ -- $\text{VaR}_{95}$    & 0.0447 & 0.1039 & 0.1619 && 0.0398 & 0.0993 & 0.1568 \\
			$\text{EXP}_{95}$ -- $\text{VaR}_{99}$    & 0.0658 & 0.1490 & 0.2253 && 0.0618 & 0.1341 & 0.2033 \\
			$\text{EXP}_{95}$ -- $\text{ES}_{99}$    & 0.0709 & 0.1802 & 0.2690 && 0.0516 & 0.1442 & 0.2132 \\
			\bottomrule
		\end{tabular}
		\begin{tablenotes}
			\scriptsize
			\item This table presents pairwise structural allocation and asset ranking distance statistics for the S\&P dataset ($N=10$) across rolling estimation windows of $w=120$ (Panel A) and $w=240$ days (Panel B). $\ell_1$ denotes the absolute weight distance, $d_K$ represents the normalized Kendall rank distance, and $F_{\mathrm{norm}}$ measures the normalized Spearman Footrule distance. $\text{VaR}^P$ and $\text{ES}^P$ denote parametric Gaussian estimates, while unscripted metrics ($\text{VaR}$, $\text{ES}$) represent historical non-parametric kernel estimates. $\text{EXP}_{95}$ corresponds to Expectiles at $\alpha=0.95$. Lower metric values represent higher compositional similarity and ordinal ranking consistency between competing risk-budgeted portfolios.
		\end{tablenotes}
	\end{threeparttable}
\end{table}

\begin{table}[htbp]
	\centering
	\begin{threeparttable}
		\caption{Portfolio allocation across alternative risk measures \\\textbf{NIKKEI ($N=187$)}}
		\label{tab_nikkei}
		\setlength{\tabcolsep}{4.5pt}
		\begin{tabular}{l ccc c ccc}
			\toprule
			& \multicolumn{3}{c}{\textbf{Panel A:} $w=120$} && \multicolumn{3}{c}{\textbf{Panel B:} $w=240$} \\
			Pairwise Comparison & $\ell_1$ & $d_K$ & $F_{\mathrm{norm}}$ && $\ell_1$ & $d_K$ & $F_{\mathrm{norm}}$ \\
			\midrule
			$\text{STD}$ -- $\text{VaR}_{95}^P$ & 0.0344 & 0.0678 & 0.0971 && 0.0208 & 0.0493 & 0.0713 \\
			$\text{STD}$ -- $\text{VaR}_{95}$   & 0.1320 & 0.1937 & 0.2695 && 0.0973 & 0.1770 & 0.2478 \\
			$\text{STD}$ -- $\text{VaR}_{99}^P$ & 0.0234 & 0.0480 & 0.0698 && 0.0146 & 0.0348 & 0.0513 \\
			$\text{STD}$ -- $\text{VaR}_{99}$   & 0.1509 & 0.2162 & 0.3002 && 0.1223 & 0.2107 & 0.2927 \\
			$\text{STD}$ -- $\text{ES}_{95}^P$  & 0.0266 & 0.0541 & 0.0782 && 0.0165 & 0.0393 & 0.0575 \\
			$\text{STD}$ -- $\text{ES}_{95}$    & 0.0880 & 0.1492 & 0.2093 && 0.0580 & 0.1222 & 0.1729 \\
			$\text{STD}$ -- $\text{ES}_{99}^P$  & 0.0203 & 0.0419 & 0.0613 && 0.0127 & 0.0304 & 0.0451 \\
			$\text{STD}$ -- $\text{ES}_{99}$    & 0.1328 & 0.2145 & 0.2982 && 0.1041 & 0.1934 & 0.2702 \\
			$\text{STD}$ -- $\text{EXP}_{95}$   & 0.0873 & 0.1417 & 0.1991 && 0.0547 & 0.1139 & 0.1610 \\
			\addlinespace
			$\text{EXP}_{95}$ -- $\text{VaR}_{95}^P$ & 0.0728 & 0.1111 & 0.1573 && 0.0471 & 0.0942 & 0.1343 \\
			$\text{EXP}_{95}$ -- $\text{ES}_{95}^P$  & 0.0744 & 0.1148 & 0.1624 && 0.0480 & 0.0965 & 0.1374 \\
			$\text{EXP}_{95}$ -- $\text{VaR}_{99}^P$ & 0.0756 & 0.1170 & 0.1653 && 0.0485 & 0.0979 & 0.1392 \\
			$\text{EXP}_{95}$ -- $\text{ES}_{99}^P$  & 0.0769 & 0.1194 & 0.1687 && 0.0491 & 0.0994 & 0.1412 \\
			$\text{EXP}_{95}$ -- $\text{ES}_{95}$    & 0.0578 & 0.0898 & 0.1275 && 0.0366 & 0.0732 & 0.1047 \\
			$\text{EXP}_{95}$ -- $\text{VaR}_{95}$    & 0.1005 & 0.1354 & 0.1895 && 0.0751 & 0.1290 & 0.1813 \\
			$\text{EXP}_{95}$ -- $\text{VaR}_{99}$    & 0.1359 & 0.1833 & 0.2555 && 0.1139 & 0.1875 & 0.2612 \\
			$\text{EXP}_{95}$ -- $\text{ES}_{99}$    & 0.1349 & 0.2059 & 0.2858 && 0.1081 & 0.1971 & 0.2746 \\
			\bottomrule
		\end{tabular}
		\begin{tablenotes}
			\footnotesize
			\item This table presents pairwise structural allocation and asset ranking distance statistics for the NIKKEI 225 dataset ($N=187$) across rolling estimation windows of $w=120$ (Panel A) and $w=240$ days (Panel B). $\ell_1$ denotes the absolute weight distance, $d_K$ represents the normalized Kendall rank distance, and $F_{\mathrm{norm}}$ measures the normalized Spearman Footrule distance. $\text{VaR}^P$ and $\text{ES}^P$ denote parametric Gaussian estimates, while unscripted metrics ($\text{VaR}$, $\text{ES}$, $\text{EXP}$) represent historical non-parametric kernel estimates.  Lower metric values represent higher compositional similarity and ordinal ranking consistency between competing risk-budgeted portfolios.
		\end{tablenotes}
	\end{threeparttable}
\end{table}

In line with theoretical expectations under Gaussian assumptions, parametric tail risk metrics ($VaR^P$ and $ES^P$) display near-perfect alignment with Standard Deviation ($STD$). Across both market universes and estimation windows, cardinal discrepancies remain virtually negligible ($\ell_1 < 0.035$ for NIKKEI and $\ell_1 < 0.015$ for S\&P), while ordinal distances approach zero ($F_{\mathrm{norm}} < 0.097$). Because parametric tail measures scale as linear transformations of volatility under elliptical distributions, their risk parity allocations theoretically collapse onto $STD$, isolating the baseline effect of empirical tail estimators. When moving to non-parametric kernel density estimates ($VaR$, $ES$, and $EXP$), empirical skewness and heavy tails induce measurable shifts across all distance metrics. Under a short 120-day estimation window ($w=120$), evaluating extreme tail events (e.g., $99\%$ confidence levels) yields noticeable divergence. For instance, comparing $STD$ to non-parametric $ES_{99}$ yields a Footrule distance $F_{\mathrm{norm}}$ of $0.2783$ for S\&P and $0.2982$ for NIKKEI, with cardinal capital reallocation ($\ell_1$) reaching up to $13.28\%$ and $15.09\%$ (for $VaR_{99}$) in the NIKKEI universe. However, a rigorous structural interpretation reveals that this divergence primarily reflects the inherent estimation noise of extreme empirical quantiles on short time horizons, rather than a fundamental breakdown of the allocation structure. First, even at its empirical maximum ($F_{\mathrm{norm}} \approx 0.30$), the ordinal shift primarily reflects localized adjacent rank swaps. Because risk parity structurally avoids extreme weight concentrations, distributing capital across the universe to balance risk contributions, small daily variations in the kernel estimation of extreme tails easily trigger rank reversals between assets with nearly identical risk profiles. Kendall's $d_K$ confirms this: even at its peak ($0.2162$ for NIKKEI $VaR_{99}$ at $w=120$), nearly $80\%$ of all asset pairs preserve their exact relative risk order, demonstrating no macro-level hierarchical inversions. Comparing market universes ($N=10$ vs. $N=187$) demonstrates the influence of portfolio dimensionality. Expanding $N$ mechanically increases absolute $\ell_1$ distances due to the summation of minor, localized weight perturbations across 187 individual constituents. Crucially, extending the rolling window from $w=120$ to $w=240$ trading days proves that much of this perturbation is transient. By doubling the sample size, estimation noise for tail metrics is significantly suppressed, inducing a systematic reduction across $\ell_1$, $d_K$, and $F_{\mathrm{norm}}$. For NIKKEI ($STD$--$ES_{95}$), $F_{\mathrm{norm}}$ drops to $0.1729$, and capital reallocation $\ell_1$ contracts to a strictly bounded $5.80\%$. In the S\&P universe, switching from $STD$ to $ES_{95}$ under $w=240$ requires reallocating merely $2.88\%$ of total capital. In conclusion, when evaluated at $w = 240$ and a $95\%$ confidence level, the resulting portfolio allocations remain qualitatively similar regardless of the risk metric used. This happens because the allocation mechanism relies primarily on the relative ranking of assets rather than their absolute risk levels. By systematically shifting capital toward safer assets and away from riskier ones, the strategy reduces the differences between the measures, keeping the portfolios closely aligned. Given the theoretical collapse of parametric tail metrics ($VaR^P$, $ES^P$) onto $STD$, evaluating their out-of-sample performance would yield redundant comparisons among identical portfolios. Consequently, the subsequent empirical evaluation restricts its focus exclusively to non-parametric candidate specifications ($STD$, $VaR_{95}$, $VaR_{99}$, $ES_{95}$, $ES_{99}$, and $EXP_{95}$). Ultimately, to determine whether these subtle allocation shifts translate into statistically significant economic gains or are absorbed by out-of-sample estimation noise, Section \ref{exp3} evaluates their performance in real-world markets.

%

\subsection{Out-of-Sample Performance}\label{exp3}
The preceding analysis demonstrates that while alternative risk metrics induce localized weight adjustments, the global portfolio architecture remains remarkably similar. Building upon these findings, this section evaluates whether these bounded allocation discrepancies convey actionable predictive signals or merely reflect uninformative statistical noise. From a portfolio management perspective, adopting a computationally intensive risk measure is operationally justified only if the resulting exposure differences generate systematic, out-of-sample excess returns. If weight differentials across risk metrics fail to produce persistent economic value, the choice of the reference measure becomes practically redundant. To formally test the out-of-sample performance of these alternative risk specifications, we construct zero-cost (long-short) spread portfolios and analyze their forward-looking performance trajectories.\footnote{Note that because we consider zero-sum portfolios, introducing transaction costs at this stage would not alter the final conclusion. }

Let $\mathbf{x}_t^{\alpha}$ and $\mathbf{x}_t^{\beta}$ denote the $N \times 1$ vectors of portfolio weights estimated at time $t$ under risk measures $\alpha$ and $\beta$, respectively. The one-day-ahead out-of-sample excess return of the spread portfolio is defined as:
\begin{equation}
	r_{t+1}^{\alpha-\beta} = \left( \mathbf{x}_t^{\alpha} - \mathbf{x}_t^{\beta} \right)^\top \mathbf{r}_{t+1},
\end{equation}
where $\mathbf{r}_{t+1}$ represents the vector of realized asset returns at time $t+1$. The corresponding cumulative performance trajectory up to time $t$ is given by $P_t^{\alpha-\beta} = \sum_{j=1}^t r_j^{\alpha-\beta}$.

\begin{figure}[htbp]
	\centering
	\begin{minipage}{0.49\textwidth}
		\centering
		\includegraphics[width=\textwidth]{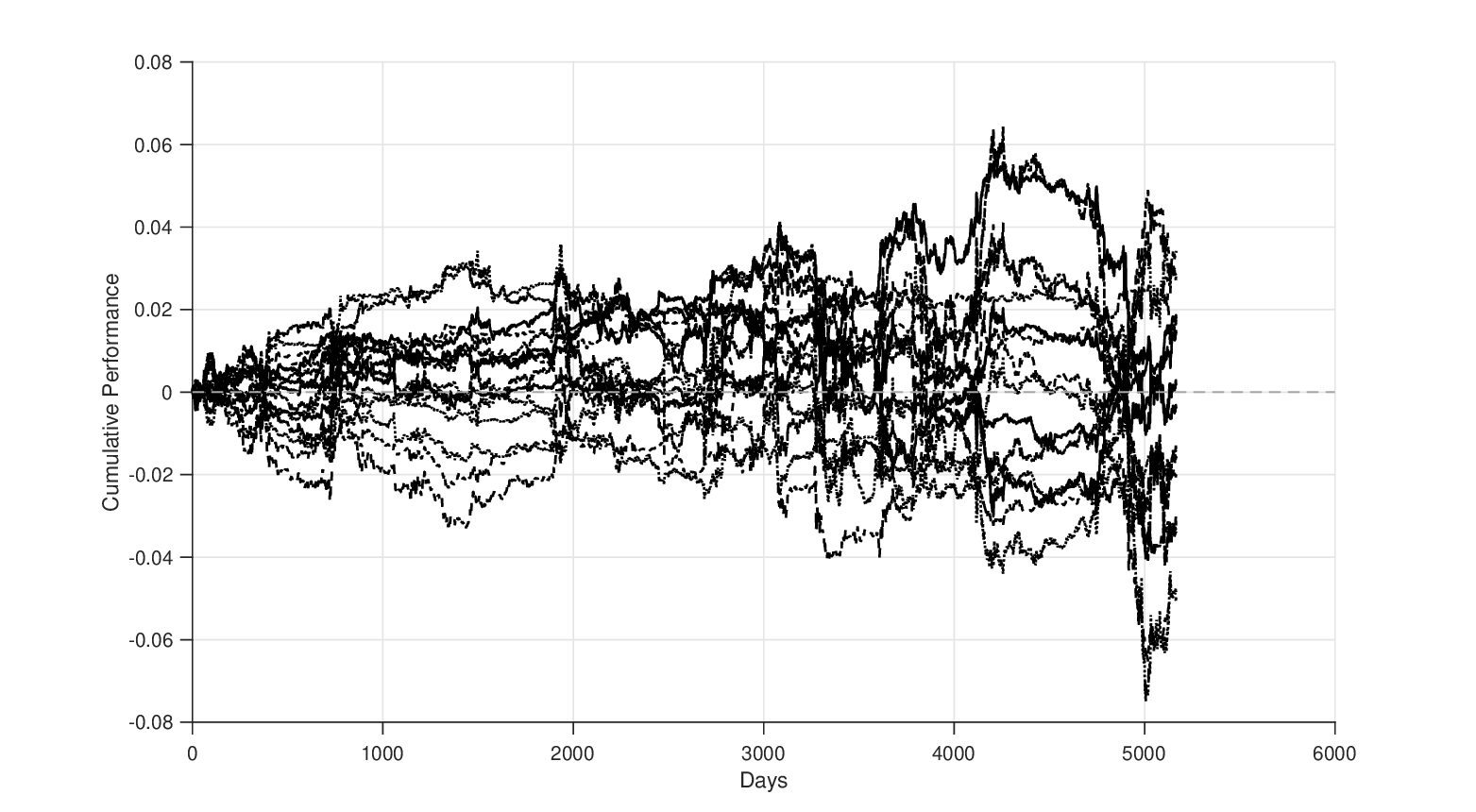}
	\end{minipage}
	\hfill
	\begin{minipage}{0.49\textwidth}
		\centering
		\includegraphics[width=\textwidth]{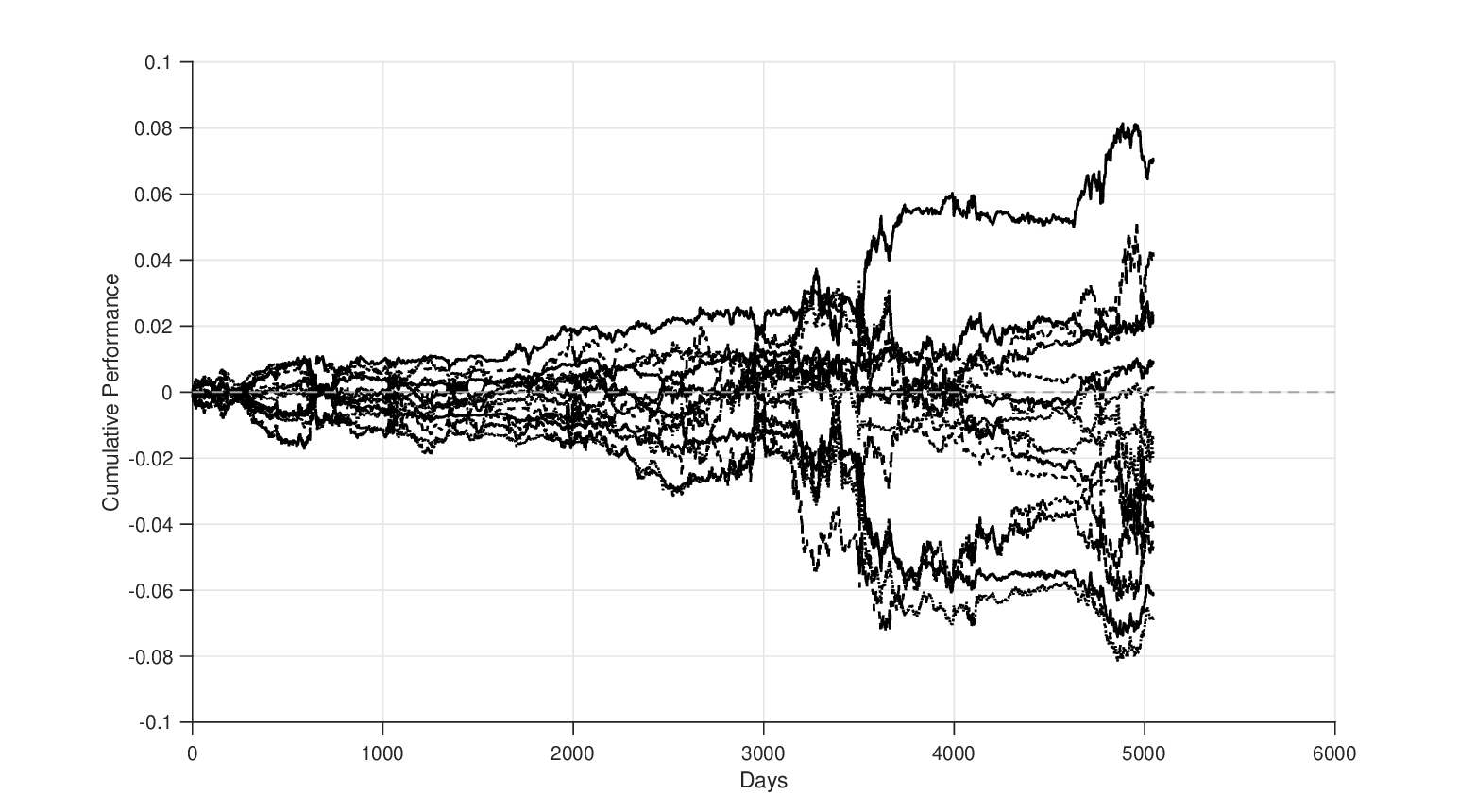}
	\end{minipage}
	\caption{S\&P dataset out-of-sample performance across all 15 pairwise long-short spread portfolios. Left panel: $w=120$ days; Right panel: $w=240$ days.}
	\label{figsp}
\end{figure}

\begin{figure}[htbp]
	\centering
	\begin{minipage}{0.49\textwidth}
		\centering
		\includegraphics[width=\textwidth]{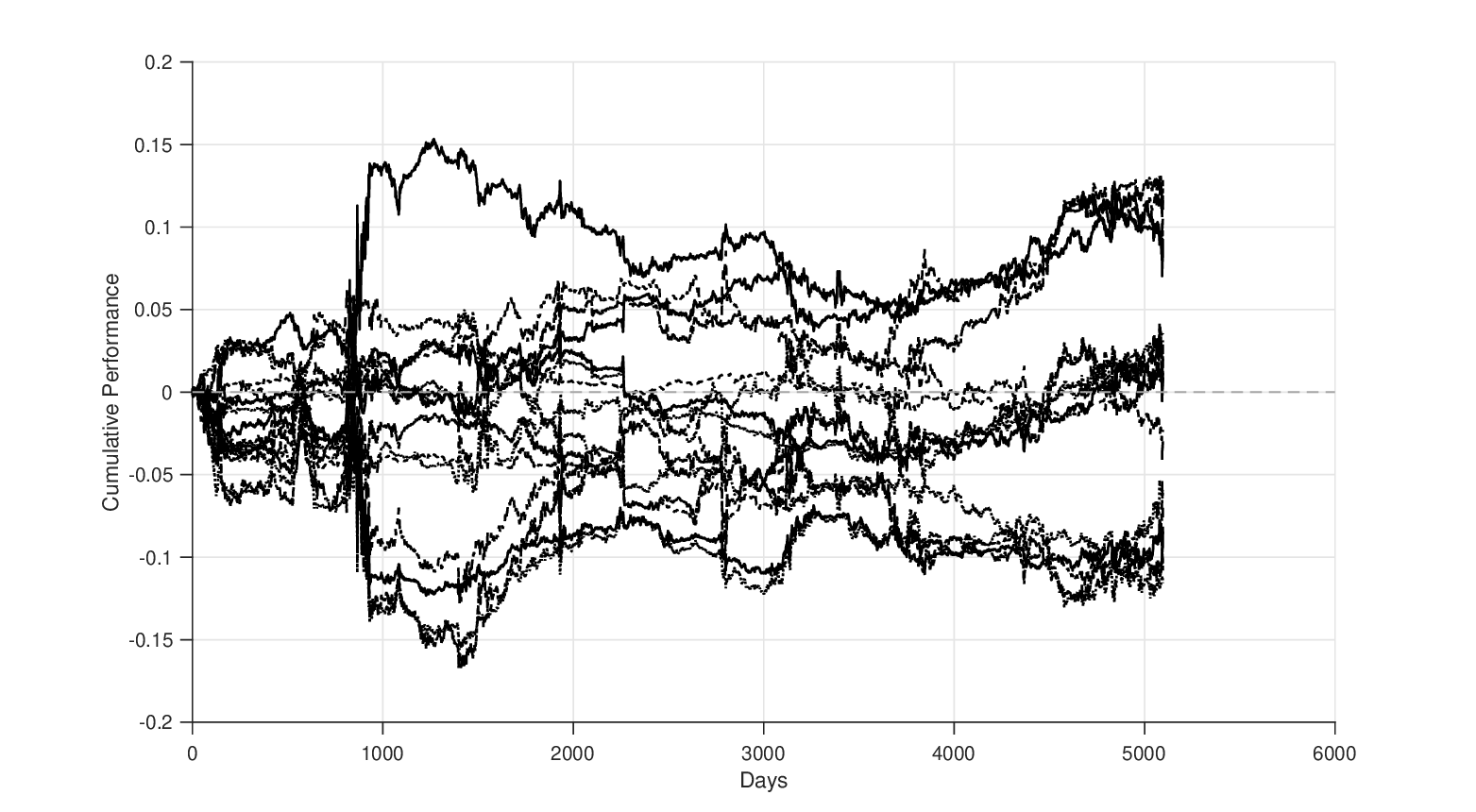}
	\end{minipage}
	\hfill
	\begin{minipage}{0.49\textwidth}
		\centering
		\includegraphics[width=\textwidth]{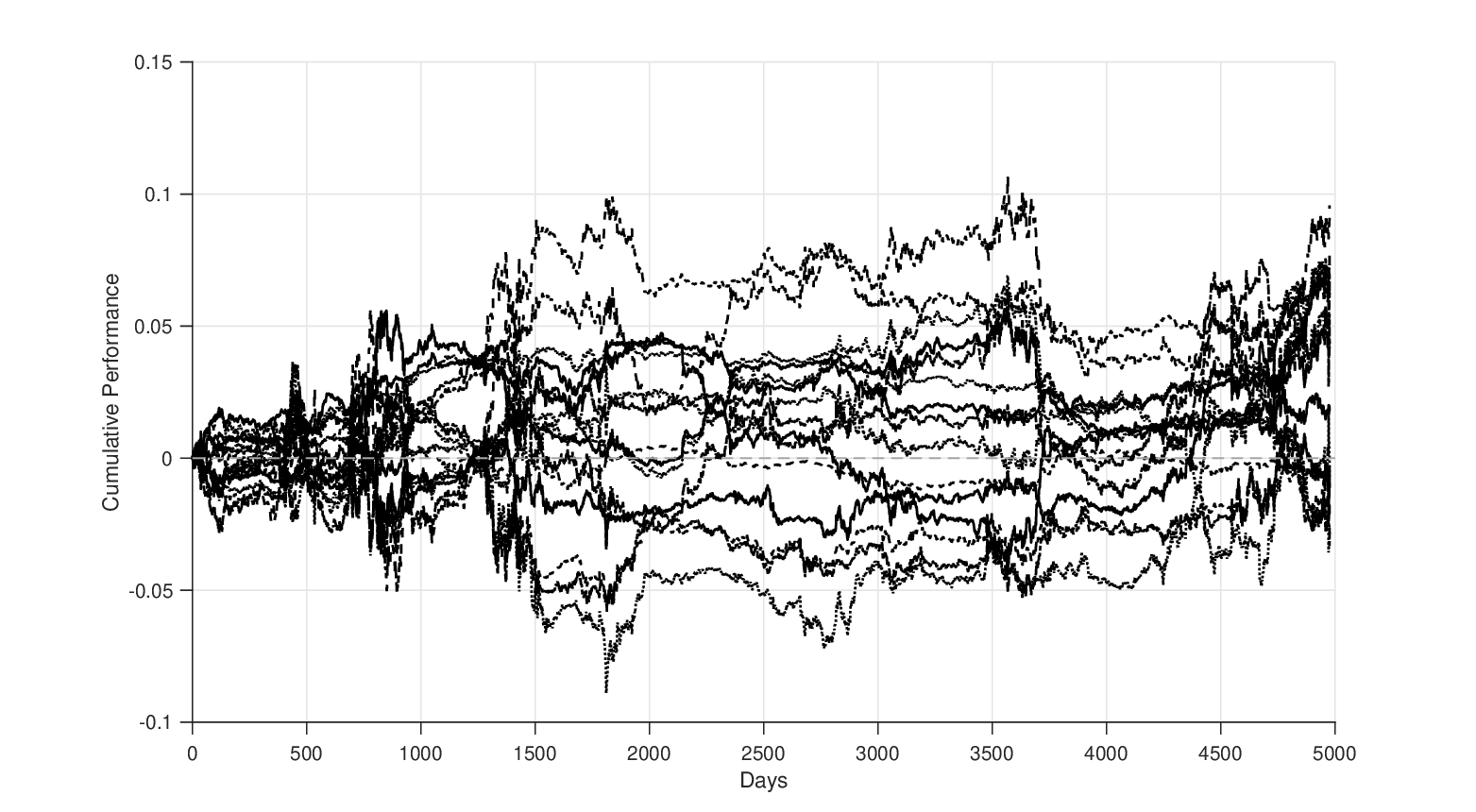}
	\end{minipage}
	\caption{NIKKEI dataset out-of-sample performance across all 15 pairwise long-short spread portfolios. Left panel: $w=120$ days; Right panel: $w=240$ days.}
	\label{fignikkei}
\end{figure}

The out-of-sample performance dynamics across all pairwise spread combinations are visually illustrated in Figure~\ref{figsp} for the S\&P and Figure~\ref{fignikkei} for the NIKKEI.

To move beyond visual inspection and rigorously test whether allocation discrepancies generate persistent outperformance, we deploy a targeted statistical framework. Following \cite{malkiel1985random}, a time series follows a random walk when future dynamics cannot be predicted on the basis of past information. In the context of spread portfolios, identifying a random walk or non-stationary unit root process in the cumulative performance path indicates that relative return dynamics are stochastic over time. However, to evaluate whether this path exhibits a profitable directional trend, one must isolate the presence of a systematic drift.

The time-series properties of the out-of-sample performance are evaluated using the following econometric tests:
\begin{description}
	\item[Augmented Dickey-Fuller (ADF) test:] Tests the null hypothesis ($H_0$) of a unit root (non-stationarity) against the alternative of stationarity \citep{dickey1979distribution}.
	\item[Phillips-Perron (PP) test:] Tests $H_0$ of a unit root, adjusting non-parametrically for serial correlation and heteroskedasticity \citep{phillips1988testing}.
	\item[KPSS test:] Tests $H_0$ of stationarity against the alternative of a unit root, serving as a direct complement to the ADF and PP tests \citep{kwiatkowski1992testing}.
	\item[Variance Ratio (VR) test:] Evaluates $H_0$ that a univariate time series in levels follows a random walk \citep{lo1988stock}.
\end{description}

While these time-series tests (ADF, PP, KPSS, and VR) are applied to the cumulative return trajectory $P_t^{\alpha-\beta}$ to evaluate persistence and stochastic dynamics, we additionally conduct a two-tailed Student's $t$-test directly on the daily out-of-sample excess return series $r_t^{\alpha-\beta}$ under $H_0: \mu = 0$. Rejection of $H_0$ indicates that allocation discrepancies between risk measures yield statistically significant non-zero excess returns.\footnote{All econometric tests are implemented using the built-in MATLAB functions.}

This dual testing framework clearly disentangles structural dynamics from economic magnitude: time-series tests determine whether cumulative performance spreads exhibit mean-reversion, persistent trends, or unforecastable random walk behavior, whereas the $t$-test assesses whether selecting a given risk metric yields systematic average outperformance.

The formal empirical test results corresponding to these out-of-sample spread portfolios are reported in Tables \ref{tab_SPrw_nonpar} and \ref{tab_nikkeirw_nonpar}.
\begin{table}[htbp]
	\centering
	\caption{Out-of-sample performance differentials across competing risk measures \\ 
		\textbf{S\&P ($N=10$)}}
	\label{tab_SPrw_nonpar}
	\small
	\begin{tabular}{lccccc}
		\toprule
		\textbf{Portfolio} & \textbf{ADF} & \textbf{PP} & \textbf{KPSS} & \textbf{VR} & \textbf{$t$-test} \\
		\midrule
		\multicolumn{6}{c}{\textbf{Panel A:} $w = 120$ } \\
		\midrule
		$\text{STD}$--$\text{VaR}_{95}$ & -1.573 (0.486) & -1.563 (0.490) & 60.791 (0.010) & 0.216 (0.829) & 0.400 (0.689) \\
		$\text{STD}$--$\text{VaR}_{99}$ & -1.056 (0.715) & -1.031 (0.725) & 30.604 (0.010) & 0.328 (0.743) & 0.674 (0.500) \\
		$\text{STD}$--$\text{ES}_{95}$  & -1.378 (0.572) & -1.354 (0.583) & 77.560 (0.010) & 0.382 (0.703) & -0.581 (0.561) \\
		$\text{STD}$--$\text{ES}_{99}$  & -1.414 (0.556) & -1.401 (0.562) & 45.323 (0.010) & 0.367 (0.713) & -0.300 (0.764) \\
		$\text{STD}$--$\text{EXP}_{95}$ & -1.452 (0.539) & -1.456 (0.537) & 89.804 (0.010) & 0.106 (0.916) & 0.523 (0.601) \\
		$\text{VaR}_{95}$--$\text{VaR}_{99}$ & -1.591 (0.477) & -1.570 (0.487) & 25.792 (0.010) & 0.458 (0.647) & 0.250 (0.803) \\
		$\text{VaR}_{95}$--$\text{ES}_{95}$  & -2.323 (0.165) & -2.315 (0.167) & 19.810 (0.010) & 0.062 (0.950) & -0.742 (0.458) \\
		$\text{VaR}_{95}$--$\text{ES}_{99}$  & -1.233 (0.636) & -1.246 (0.630) & 16.130 (0.010) & -0.230 (0.818) & -0.439 (0.660) \\
		$\text{VaR}_{95}$--$\text{EXP}_{95}$ & -2.764 (0.064) & -2.723 (0.070) & 11.816 (0.010) & 0.321 (0.748) & -0.106 (0.916) \\
		$\text{VaR}_{99}$--$\text{ES}_{95}$  & -0.237 (0.931) & -0.259 (0.928) & 19.369 (0.010) & -0.270 (0.787) & -1.191 (0.234) \\
		$\text{VaR}_{99}$--$\text{ES}_{99}$  & -0.303 (0.922) & -0.324 (0.919) & 16.903 (0.010) & -0.118 (0.906) & -0.754 (0.451) \\
		$\text{VaR}_{99}$--$\text{EXP}_{95}$ & -1.170 (0.664) & -1.176 (0.661) & 27.759 (0.010) & -0.087 (0.931) & -0.412 (0.680) \\
		$\text{ES}_{95}$--$\text{ES}_{99}$    & -1.444 (0.543) & -1.451 (0.540) & 20.065 (0.010) & -0.155 (0.877) & 0.037 (0.970) \\
		$\text{ES}_{95}$--$\text{EXP}_{95}$  & -1.418 (0.554) & -1.405 (0.560) & 49.628 (0.010) & -0.059 (0.953) & 1.626 (0.104) \\
		$\text{ES}_{99}$--$\text{EXP}_{95}$  & -0.986 (0.746) & -1.002 (0.738) & 16.873 (0.010) & -0.209 (0.834) & 0.543 (0.587) \\
		\midrule
		\multicolumn{6}{c}{\textbf{Panel B:} $w = 240$ } \\
		\midrule
		$\text{STD}$--$\text{VaR}_{95}$ & -0.401 (0.906) & -0.400 (0.907) & 69.925 (0.010) & 0.094 (0.925) & 1.629 (0.103) \\
		$\text{STD}$--$\text{VaR}_{99}$ & -1.178 (0.660) & -1.156 (0.670) & 44.934 (0.010) & 0.190 (0.850) & 0.773 (0.440) \\
		$\text{STD}$--$\text{ES}_{95}$  & -2.267 (0.183) & -2.241 (0.192) & 19.983 (0.010) & 0.381 (0.703) & 0.051 (0.960) \\
		$\text{STD}$--$\text{ES}_{99}$  & -1.184 (0.658) & -1.144 (0.676) & 24.799 (0.010) & 0.621 (0.535) & 0.751 (0.453) \\
		$\text{STD}$--$\text{EXP}_{95}$ & -2.515 (0.112) & -2.495 (0.117) & 60.704 (0.010) & 0.205 (0.837) & 0.412 (0.681) \\
		$\text{VaR}_{95}$--$\text{VaR}_{99}$ & -1.795 (0.387) & -1.802 (0.384) & 36.546 (0.010) & -0.102 (0.919) & -0.459 (0.646) \\
		$\text{VaR}_{95}$--$\text{ES}_{95}$  & -0.523 (0.883) & -0.519 (0.884) & 61.658 (0.010) & 0.152 (0.879) & -1.701 (0.089) \\
		$\text{VaR}_{95}$--$\text{ES}_{99}$  & -1.778 (0.395) & -1.776 (0.396) & 28.975 (0.010) & 0.156 (0.876) & -0.795 (0.426) \\
		$\text{VaR}_{95}$--$\text{EXP}_{95}$ & -0.141 (0.943) & -0.142 (0.943) & 87.548 (0.010) & 0.088 (0.930) & -1.852 (0.064) \\
		$\text{VaR}_{99}$--$\text{ES}_{95}$  & -0.817 (0.813) & -0.824 (0.811) & 49.703 (0.010) & -0.088 (0.930) & -0.912 (0.362) \\
		$\text{VaR}_{99}$--$\text{ES}_{99}$  & -2.271 (0.182) & -2.261 (0.185) & 37.196 (0.010) & 0.097 (0.923) & -0.344 (0.731) \\
		$\text{VaR}_{99}$--$\text{EXP}_{95}$ & -0.996 (0.741) & -1.006 (0.737) & 60.044 (0.010) & -0.116 (0.908) & -0.688 (0.491) \\
		$\text{ES}_{95}$--$\text{ES}_{99}$    & -1.294 (0.609) & -1.260 (0.624) & 65.783 (0.010) & 0.519 (0.603) & 0.748 (0.455) \\
		$\text{ES}_{95}$--$\text{EXP}_{95}$  & -2.607 (0.092) & -2.554 (0.103) & 63.558 (0.010) & 0.890 (0.373) & 0.607 (0.544) \\
		$\text{ES}_{99}$--$\text{EXP}_{95}$  & -1.793 (0.388) & -1.764 (0.401) & 75.864 (0.010) & 0.409 (0.683) & -0.395 (0.693) \\
		\bottomrule
	\end{tabular}
	\begin{minipage}{\textwidth}
		\vspace{1ex}
		\footnotesize Test statistics are reported with $p$-values in parentheses. ADF, PP, KPSS, and Variance Ratio (VR) tests are performed on cumulative portfolio returns $P_t^{\alpha-\beta}$. ADF and PP test $H_0$ of a unit root vs. trend-stationarity. KPSS tests $H_0$ of trend-stationarity. VR tests $H_0$ of a random walk with heteroskedasticity robustness. Student's $t$-test is performed on daily returns $r_t^{\alpha-\beta}$, testing $H_0: \mu = 0$ (zero mean excess return).
	\end{minipage}
\end{table}
\begin{table}[htbp]
	\centering
	\caption{Out-of-sample performance differentials across competing risk measures \\ 
		\textbf{NIKKEI ($N=187$)}}
	\label{tab_nikkeirw_nonpar}
	\small
	\begin{tabular}{lccccc}
		\toprule
		\textbf{Portfolio} & \textbf{ADF} & \textbf{PP} & \textbf{KPSS} & \textbf{VR} & \textbf{$t$-test} \\
		\midrule
		\multicolumn{6}{c}{\textbf{Panel A:} $w = 120$ } \\
		\midrule
		$\text{STD}$--$\text{VaR}_{95}$ & -2.603 (0.093) & -2.505 (0.115) & 53.047 (0.010) & 1.100 (0.271) & 0.717 (0.473) \\
		$\text{STD}$--$\text{VaR}_{99}$ & -1.559 (0.492) & -1.503 (0.517) & 47.770 (0.010) & 0.562 (0.574) & 1.169 (0.243) \\
		$\text{STD}$--$\text{ES}_{95}$  & -0.870 (0.797) & -0.818 (0.813) & 55.332 (0.010) & 0.731 (0.465) & 0.599 (0.549) \\
		$\text{STD}$--$\text{ES}_{99}$  & -0.108 (0.947) & -0.035 (0.954) & 37.719 (0.010) & 1.097 (0.273) & 1.372 (0.170) \\
		$\text{STD}$--$\text{EXP}_{95}$ & -1.614 (0.468) & -1.563 (0.490) & 55.690 (0.010) & 0.923 (0.356) & 0.190 (0.849) \\
		$\text{VaR}_{95}$--$\text{VaR}_{99}$ & -2.296 (0.173) & -2.182 (0.216) & 50.643 (0.010) & 0.960 (0.337) & 0.146 (0.884) \\
		$\text{VaR}_{95}$--$\text{ES}_{95}$  & -3.116 (0.026) & -3.008 (0.034) & 50.007 (0.010) & 1.028 (0.304) & -0.436 (0.663) \\
		$\text{VaR}_{95}$--$\text{ES}_{99}$  & -1.610 (0.469) & -1.530 (0.504) & 38.152 (0.010) & 0.867 (0.386) & 0.193 (0.847) \\
		$\text{VaR}_{95}$--$\text{EXP}_{95}$ & -3.272 (0.017) & -3.189 (0.021) & 47.266 (0.010) & 0.924 (0.355) & -0.695 (0.487) \\
		$\text{VaR}_{99}$--$\text{ES}_{95}$  & -2.502 (0.116) & -2.455 (0.127) & 9.892 (0.010) & 0.420 (0.674) & -0.994 (0.320) \\
		$\text{VaR}_{99}$--$\text{ES}_{99}$  & -2.490 (0.118) & -2.356 (0.155) & 24.230 (0.010) & 1.650 (0.099) & 0.061 (0.952) \\
		$\text{VaR}_{99}$--$\text{EXP}_{95}$ & -1.665 (0.445) & -1.588 (0.479) & 30.262 (0.010) & 1.497 (0.134) & -1.102 (0.270) \\
		$\text{ES}_{95}$--$\text{ES}_{99}$    & -0.949 (0.762) & -0.893 (0.787) & 27.626 (0.010) & 1.311 (0.190) & 1.097 (0.273) \\
		$\text{ES}_{95}$--$\text{EXP}_{95}$  & -1.671 (0.442) & -1.603 (0.472) & 47.884 (0.010) & 0.319 (0.750) & -0.465 (0.642) \\
		$\text{ES}_{99}$--$\text{EXP}_{95}$  & -0.576 (0.873) & -0.512 (0.886) & 21.943 (0.010) & 1.348 (0.178) & -1.163 (0.245) \\
		\midrule
		\multicolumn{6}{c}{\textbf{Panel B:} $w = 240$ } \\
		\midrule
		$\text{STD}$--$\text{VaR}_{95}$ & -1.828 (0.373) & -1.720 (0.420) & 48.054 (0.010) & 2.251 (0.024) & 0.267 (0.789) \\
		$\text{STD}$--$\text{VaR}_{99}$ & -1.871 (0.354) & -1.842 (0.366) & 88.467 (0.010) & 0.650 (0.516) & 1.098 (0.272) \\
		$\text{STD}$--$\text{ES}_{95}$  & -0.207 (0.935) & -0.138 (0.943) & 59.725 (0.010) & 0.692 (0.489) & 2.137 (0.133) \\
		$\text{STD}$--$\text{ES}_{99}$  & -1.011 (0.734) & -0.947 (0.763) & 41.437 (0.010) & 0.416 (0.677) & 1.070 (0.285) \\
		$\text{STD}$--$\text{EXP}_{95}$ & -1.122 (0.685) & -0.954 (0.760) & 54.415 (0.010) & 2.173 (0.030) & 1.739 (0.082) \\
		$\text{VaR}_{95}$--$\text{VaR}_{99}$ & -1.622 (0.464) & -1.581 (0.482) & 74.909 (0.010) & 0.906 (0.365) & 0.701 (0.483) \\
		$\text{VaR}_{95}$--$\text{ES}_{95}$  & -1.102 (0.694) & -1.057 (0.714) & 50.040 (0.010) & 0.830 (0.406) & 0.842 (0.400) \\
		$\text{VaR}_{95}$--$\text{ES}_{99}$  & -1.778 (0.395) & -1.726 (0.418) & 12.922 (0.010) & 0.844 (0.399) & 0.518 (0.604) \\
		$\text{VaR}_{95}$--$\text{EXP}_{95}$ & -1.135 (0.680) & -1.064 (0.711) & 53.936 (0.010) & 1.195 (0.232) & 0.860 (0.390) \\
		$\text{VaR}_{99}$--$\text{ES}_{95}$  & -2.530 (0.109) & -2.431 (0.133) & 69.957 (0.010) & 1.605 (0.108) & -0.293 (0.769) \\
		$\text{VaR}_{99}$--$\text{ES}_{99}$  & -2.065 (0.267) & -1.970 (0.310) & 83.164 (0.010) & 2.396 (0.017) & -0.276 (0.783) \\
		$\text{VaR}_{99}$--$\text{EXP}_{95}$ & -2.328 (0.164) & -2.249 (0.189) & 71.894 (0.010) & 1.473 (0.141) & -0.400 (0.689) \\
		$\text{ES}_{95}$--$\text{ES}_{99}$    & -2.390 (0.145) & -2.303 (0.171) & 60.797 (0.010) & 1.150 (0.250) & -0.049 (0.961) \\
		$\text{ES}_{95}$--$\text{EXP}_{95}$  & -2.020 (0.288) & -1.968 (0.311) & 30.069 (0.010) & 0.877 (0.380) & -0.486 (0.627) \\
		$\text{ES}_{99}$--$\text{EXP}_{95}$  & -2.535 (0.108) & -2.447 (0.129) & 41.422 (0.010) & 0.962 (0.336) & -0.115 (0.908) \\
		\bottomrule
	\end{tabular}
	\begin{minipage}{\textwidth}
		\vspace{1ex}
		\footnotesize Test statistics are reported with $p$-values in parentheses. ADF, PP, KPSS, and Variance Ratio (VR) tests are performed on cumulative portfolio returns $P_t^{\alpha-\beta}$. ADF and PP test $H_0$ of a unit root vs. trend-stationarity. KPSS tests $H_0$ of trend-stationarity. VR tests $H_0$ of a random walk with heteroskedasticity robustness. Student's $t$-test is performed on daily returns $r_t^{\alpha-\beta}$, testing $H_0: \mu = 0$ (zero mean excess return).
	\end{minipage}
\end{table}
The empirical results strongly support the hypothesis that the structural similarities across risk-based portfolios translate into statistically indistinguishable out-of-sample performances. Across both the S\&P and NIKKEI datasets, and under both estimation windows ($w=120$ and $w=240$), the Student's $t$-tests reveal that the mean daily excess returns of the long-short spread portfolios are indistinguishable from zero. Notably, not a single pairwise combination produces a statistically significant outperformance at the 5\% significance level. More broadly, the time-series evidence consistently describes all cumulative wealth paths as unrewarded noise. The failure to reject the unit root null in the ADF and PP tests, combined with the universal rejection of stationarity by the KPSS test and the validation provided by the VR test, formally classifies these portfolio trajectories as non-stationary random walks. Crucially, because the associated drift is statistically zero at the 10\% significance level across all cases, these paths lack any reliable, predictable directional trend. From an asset management perspective, these findings hold significant practical implications: they confirm that the marginal weight deviations induced by asymmetric or tail-focused risk measures (such as Expected Shortfall or Expectiles) do not unearth hidden predictive performance.

\begin{figure}[htbp]
	\centering
	\begin{minipage}{0.49\textwidth}
		\centering
		\includegraphics[width=\textwidth]{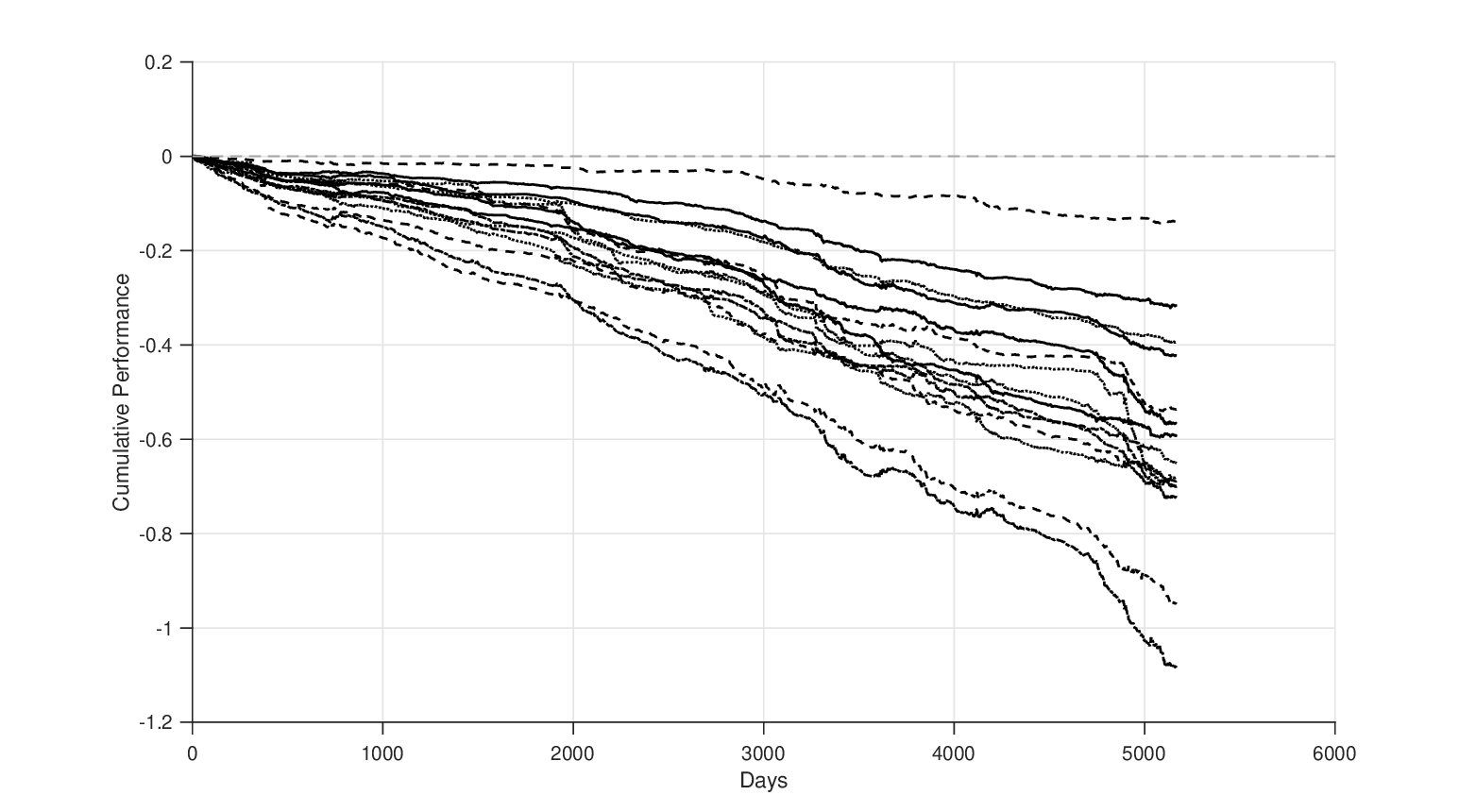}
	\end{minipage}
	\hfill
	\begin{minipage}{0.49\textwidth}
		\centering
		\includegraphics[width=\textwidth]{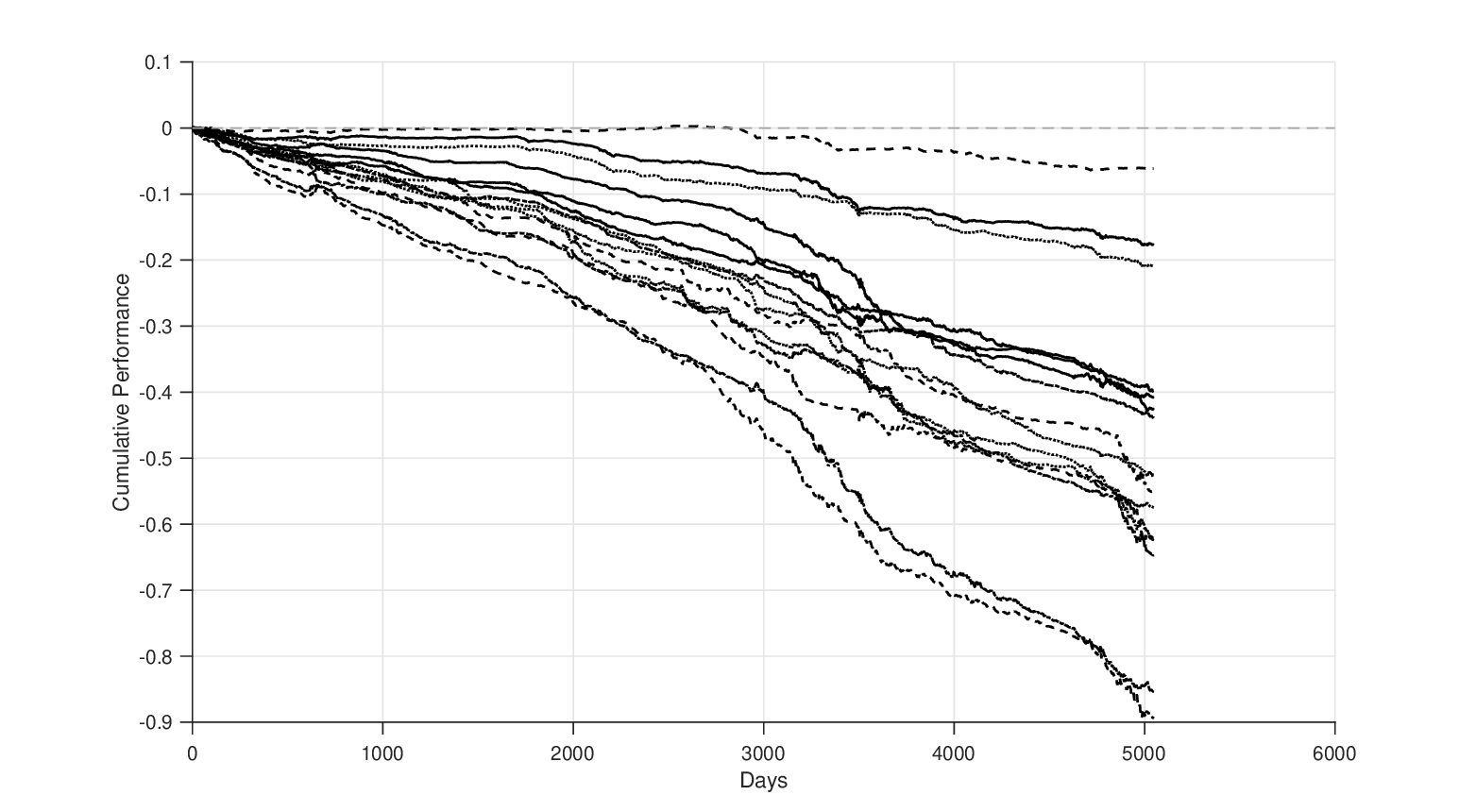}
	\end{minipage}
	\caption{S\&P dataset out-of-sample performance across all 15 pairwise long-short spread portfolios with transaction costs. Left panel: $w=120$ days; Right panel: $w=240$ days.}
	\label{figspcosti}
\end{figure}

While the previous analysis is conducted assuming frictionless markets, we extend our empirical evaluation to account for market frictions. Specifically, Figure \ref{figspcosti} illustrates the out-of-sample wealth erosion induced by portfolio rebalancing under proportional transaction costs of 10 basis points and a 5\% turnover rebalancing threshold. Notably, this result is invariant to the direction of the long-short spread: inverting the portfolio leg allocations yields identical conclusions, as trading costs eventually erode out-of-sample performance regardless of the sign of the difference. 

Consequently, within the context of our experimental setup, the choice among different risk metrics seems to exert a limited impact on out-of-sample portfolio performance under risk parity.

\subsection{Randomized Target Risk Budgets}\label{exp4}

This section validates the robustness of the empirical findings obtained in Sections~\ref{exp1}--\ref{exp3} by generalizing the baseline risk-budgeting specification. Specifically, we extend the experimental design across $ 100$  simulations, in which the target risk budget vector $\mathbf{x}^b$ is uniformly sampled over the unit simplex at each iteration. This setup stress-tests the risk budgeting framework across heterogeneous allocation regimes, including regions close to the boundaries of the simplex. In the interest of conciseness, we illustrate our findings using the S\&P dataset.

First, we examine the numerical allocation stability, confirming that the patterns documented in Section~\ref{exp1} carry over to this generalized setting. As shown in Table~\ref{tabl1rb_sp}, the $\ell_1$ distance between consecutive portfolio allocations remains small across all risk measures. In particular, standard deviation ($\text{STD}$) and the parametric Gaussian metrics ($\text{VaR}^{P}$ and $\text{ES}^{P}$) exhibit remarkably similar stability profiles, characterized by minimal dispersion and contained extreme shifts. Conversely, historical non-parametric estimators ($\text{VaR}$, $\text{ES}$, and $\text{EXP}_{95}$) display moderately higher variability and larger maximum $\ell_1$ distances, reflecting their greater sensitivity to extreme events.
\begin{table}[h!]
	\centering
	\begin{threeparttable}
		\caption{Risk budgeting allocation stability}
		\label{tabl1rb_sp}
		\footnotesize
		\setlength{\tabcolsep}{4.5pt} 
		\begin{tabular}{ll cccccccccc}
			\toprule
			& & $STD$ & $VaR_{95}$ & $VaR_{95}^{P}$ & $VaR_{99}$ & $VaR_{99}^{P}$ & $ES_{95}$ & $ES_{95}^{P}$ & $ES_{99}$ & $ES_{99}^{P}$ & $EXP_{95}$ \\
			\midrule
			\multicolumn{12}{l}{\textbf{S\&P (N = 10)}} \\[3pt]
			$w = 120$ & Mean & 0.0030 & 0.0052 & 0.0037 & 0.0045 & 0.0034 & 0.0030 & 0.0034 & 0.0033 & 0.0033 & 0.0042 \\
			& Std & 0.0034 & 0.0130 & 0.0040 & 0.0196 & 0.0038 & 0.0085 & 0.0039 & 0.0165 & 0.0037 & 0.0073 \\
			& Max & 0.0699 & 0.3394 & 0.0751 & 0.4966 & 0.0736 & 0.2504 & 0.0740 & 0.4387 & 0.0731 & 0.1620 \\
			
			\addlinespace
			$w = 240$ & Mean & 0.0014 & 0.0025 & 0.0018 & 0.0023 & 0.0016 & 0.0014 & 0.0016 & 0.0015 & 0.0016 & 0.0019 \\
			& Std & 0.0019 & 0.0071 & 0.0022 & 0.0119 & 0.0021 & 0.0042 & 0.0021 & 0.0083 & 0.0021 & 0.0036 \\
			& Max & 0.0519 & 0.2355 & 0.0551 & 0.3238 & 0.0531 & 0.0820 & 0.0537 & 0.2673 & 0.0524 & 0.0578 \\
			
			\bottomrule
		\end{tabular}
		
		\begin{tablenotes}
			\scriptsize
			\item This table presents summary statistics for portfolio allocation stability measured via the $\ell_1$ norm distance. Results are reported for the S\&P dataset across rolling estimation windows of $w = 120$ and $w = 240$ days. $\text{VaR}^{\text{P}}$ and $\text{ES}^{\text{P}}$ denote parametric Gaussian estimates, while unscripted metrics ($\text{VaR}$, $\text{ES}$, $\text{EXP}$) represent historical non-parametric kernel estimates.
		\end{tablenotes}
	\end{threeparttable}
\end{table}
 
 Across all specifications, expanding the rolling estimation window from $w = 120$ to $w = 240$ days substantially reduces the $\ell_1$ distance and shrinks the dispersion across competing risk metrics.

Second, we verify whether the cross-metric structural similarities identified in Section~\ref{exp2} hold across arbitrary risk budgets.
\begin{table}[h!]
	\centering
	\begin{threeparttable}
		\caption{Portfolio allocation across alternative risk measures under randomized target risk budgets \\\textbf{S\&P ($N=10$, $M=100$)}}
		\label{tab_sp_mc}
		
		\setlength{\tabcolsep}{4.5pt}
		\begin{tabular}{l ccc c ccc}
			\toprule
			& \multicolumn{3}{c}{\textbf{Panel A:} $w=120$} && \multicolumn{3}{c}{\textbf{Panel B:} $w=240$} \\
			\cmidrule(lr){2-4} \cmidrule(lr){6-8}
			Pairwise Comparison & $\ell_1$ & $d_K$ & $F_{\text{norm}}$ && $\ell_1$ & $d_K$ & $F_{\text{norm}}$ \\
			\midrule
			$\text{STD}$ -- $\text{VaR}_{95}^P$ & 0.0143 & 0.0123 & 0.0216 && 0.0095 & 0.0080 & 0.0141 \\
			$\text{STD}$ -- $\text{VaR}_{95}$   & 0.0550 & 0.0448 & 0.0746 && 0.0474 & 0.0371 & 0.0626 \\
			$\text{STD}$ -- $\text{VaR}_{99}^P$ & 0.0100 & 0.0085 & 0.0151 && 0.0066 & 0.0056 & 0.0099 \\
			$\text{STD}$ -- $\text{VaR}_{99}$   & 0.0700 & 0.0516 & 0.0853 && 0.0618 & 0.0457 & 0.0761 \\
			$\text{STD}$ -- $\text{ES}_{95}^P$  & 0.0113 & 0.0097 & 0.0171 && 0.0075 & 0.0063 & 0.0112 \\
			$\text{STD}$ -- $\text{ES}_{95}$    & 0.0386 & 0.0302 & 0.0517 && 0.0275 & 0.0206 & 0.0360 \\
			$\text{STD}$ -- $\text{ES}_{99}^P$  & 0.0087 & 0.0074 & 0.0132 && 0.0058 & 0.0048 & 0.0086 \\
			$\text{STD}$ -- $\text{ES}_{99}$    & 0.0669 & 0.0507 & 0.0842 && 0.0473 & 0.0347 & 0.0589 \\
			$\text{STD}$ -- $\text{EXP}_{95}$   & 0.0346 & 0.0283 & 0.0485 && 0.0247 & 0.0192 & 0.0334 \\
			\addlinespace
			$\text{EXP}_{95}$ -- $\text{VaR}_{95}^P$ & 0.0290 & 0.0234 & 0.0404 && 0.0221 & 0.0169 & 0.0295 \\
			$\text{EXP}_{95}$ -- $\text{ES}_{95}^P$  & 0.0297 & 0.0240 & 0.0414 && 0.0224 & 0.0171 & 0.0299 \\
			$\text{EXP}_{95}$ -- $\text{VaR}_{99}^P$ & 0.0301 & 0.0244 & 0.0420 && 0.0225 & 0.0173 & 0.0302 \\
			$\text{EXP}_{95}$ -- $\text{ES}_{99}^P$  & 0.0306 & 0.0248 & 0.0426 && 0.0227 & 0.0174 & 0.0305 \\
			$\text{EXP}_{95}$ -- $\text{ES}_{95}$    & 0.0246 & 0.0197 & 0.0342 && 0.0181 & 0.0141 & 0.0248 \\
			$\text{EXP}_{95}$ -- $\text{VaR}_{95}$   & 0.0404 & 0.0328 & 0.0553 && 0.0362 & 0.0289 & 0.0491 \\
			$\text{EXP}_{95}$ -- $\text{VaR}_{99}$   & 0.0641 & 0.0482 & 0.0798 && 0.0572 & 0.0432 & 0.0722 \\
			$\text{EXP}_{95}$ -- $\text{ES}_{99}$    & 0.0678 & 0.0518 & 0.0856 && 0.0496 & 0.0364 & 0.0618 \\
			\bottomrule
		\end{tabular}
		\begin{tablenotes}
			\scriptsize
			\item Notes: This table presents pairwise structural allocation and asset ranking distance statistics for the S\&P dataset ($N=10$), averaged across $M=100$ randomized target risk budget simulations and rolling estimation windows of $w=120$ (Panel A) and $w=240$ days (Panel B). 
			$\text{VaR}^P$ and $\text{ES}^P$ denote parametric Gaussian estimates, while unscripted metrics ($\text{VaR}$, $\text{ES}$) represent historical non-parametric kernel estimates. 
		\end{tablenotes}
	\end{threeparttable}
\end{table}
 Table~\ref{tab_sp_mc} reports $\ell_1$, $d_K$ and $F_{\text{norm}}$ distance metrics across the 100 simulation runs, where lower metric values indicate higher compositional similarity and ordinal ranking consistency between competing risk-budgeted portfolios.  Two clear structural patterns emerge. First, portfolios constructed under $\text{STD}$ and parametric Gaussian tail measures ($\text{VaR}^{P}$, $\text{ES}^{P}$) remain virtually indistinguishable: their pairwise $\ell_1$ distances never exceed $0.0143$ for $w=120$ (and drop below $0.0095$ for $w=240$), while rank distances remain close to zero ($d_K \le 0.0123$ and $F_{\text{norm}} \le 0.0216$), indicating near-identical asset weightings and hierarchical rankings. Second, more noticeable compositional divergences arise when comparing $\text{STD}$ or $\text{EXP}_{95}$ against non-parametric tail estimators ($\text{VaR}_{99}$ and $\text{ES}_{99}$), where $\ell_1$ distances reach up to $0.0700$ under $w=120$. Even in these cases, however, rank dissimilarities remain contained ($d_K \le 0.0518$ and $F_{\text{norm}} \le 0.0856$, dropping below $0.0457$ and $0.0761$, respectively, under $w=240$), confirming that the relative ordering of asset allocations is largely preserved and further converges as the estimation window increases.
 
Finally, we extend the experiment of Section \ref{exp3} to the risk budgeting framework to evaluate whether these localized weight differences generate statistically significant and persistent out-of-sample return differentials. Table \ref{tab:sp_sim_results} reports the non-rejection rates (out of 100 simulation runs at the 5\% significance level) for unit-root, random-walk, and zero-mean tests applied to the pairwise long-short spread portfolios.

\begin{table}[h!]

	\caption{Non-rejection rates of stationarity and random walk hypotheses \textbf{S\&P ($N=10$)}}
	\label{tab:sp_sim_results}
	\footnotesize
	\setlength{\tabcolsep}{0pt}
	\begin{tabular*}{\textwidth}{@{\extracolsep{\fill}} l cccc cccc @{}}
		\toprule
		& \multicolumn{4}{c}{\textbf{Panel A: $w = 120$}} & \multicolumn{4}{c}{\textbf{Panel B: $w = 240$}} \\
		\cmidrule(lr){2-5} \cmidrule(lr){6-9}
		\textbf{Portfolio} & \textbf{ADF} & \textbf{PP} & \textbf{VR} & \textbf{$t$-test} & \textbf{ADF} & \textbf{PP} & \textbf{VR} & \textbf{$t$-test} \\
		\midrule
		$\text{STD}$ -- $\text{VaR}_{95}$     & 99  & 99  & 98  & 99  & 90  & 90  & 100 & 100 \\
		$\text{STD}$ -- $\text{VaR}_{99}$     & 100 & 100 & 100 & 98  & 95  & 95  & 100 & 100 \\
		$\text{STD}$ -- $\text{ES}_{95}$      & 94  & 94  & 100 & 100 & 93  & 93  & 100 & 100 \\
		$\text{STD}$ -- $\text{ES}_{99}$      & 99  & 99  & 100 & 100 & 96  & 96  & 99  & 99  \\
		$\text{STD}$ -- $\text{EXP}_{95}$     & 100 & 100 & 100 & 100 & 92  & 92  & 100 & 100 \\
		$\text{VaR}_{95}$ -- $\text{VaR}_{99}$ & 95  & 95  & 100 & 98  & 91  & 91  & 95  & 100 \\
		$\text{VaR}_{95}$ -- $\text{ES}_{95}$  & 88  & 88  & 99  & 100 & 90  & 90  & 100 & 100 \\
		$\text{VaR}_{95}$ -- $\text{ES}_{99}$  & 99  & 99  & 100 & 99  & 69  & 69  & 100 & 100 \\
		$\text{VaR}_{95}$ -- $\text{EXP}_{95}$ & 91  & 91  & 97  & 99  & 91  & 91  & 100 & 100 \\
		$\text{VaR}_{99}$ -- $\text{ES}_{95}$  & 98  & 98  & 100 & 97  & 98  & 98  & 100 & 99  \\
		$\text{VaR}_{99}$ -- $\text{ES}_{99}$  & 100 & 100 & 100 & 100 & 90  & 90  & 100 & 100 \\
		$\text{VaR}_{99}$ -- $\text{EXP}_{95}$ & 95  & 95  & 100 & 98  & 98  & 98  & 100 & 99  \\
		$\text{ES}_{95}$ -- $\text{ES}_{99}$   & 99  & 99  & 100 & 98  & 84  & 84  & 98  & 99  \\
		$\text{ES}_{95}$ -- $\text{EXP}_{95}$ & 86  & 86  & 100 & 99  & 91  & 91  & 100 & 100 \\
		$\text{ES}_{99}$ -- $\text{EXP}_{95}$ & 100 & 100 & 100 & 98  & 85  & 85  & 99  & 100 \\
		\bottomrule
	\end{tabular*}
	\begin{minipage}{\textwidth}
		\vspace{1ex}
 Percentage of 100 simulations failing to reject the null hypothesis at the 5\% significance level for the S\&P dataset. ADF: Augmented Dickey-Fuller test ($H_0$: Unit root); PP: Phillips-Perron test ($H_0$: Unit root); VR: Variance Ratio test ($H_0$: Random walk); $t$-Test: Student's $t$-test ($H_0$: Zero mean arbitrage return). The KPSS test is omitted as it consistently yields 100\% non-stationarity rejection across all iterations.
	\end{minipage}
\end{table}

The empirical results provide a clear answer as to whether alternative risk metrics generate actionable performance advantages. From a portfolio management perspective, selecting one risk measure over another is justified only if the resulting weight discrepancies generate persistent out-of-sample outperformance.  However, across all portfolio pairs and estimation windows, Student's $t$-test fails to reject the null hypothesis of a zero mean spread return in 97\% to 100\% of the simulations. Furthermore, the Augmented Dickey--Fuller (ADF) and Phillips--Perron (PP) tests fail to reject the unit-root hypothesis in the vast majority of runs (typically between 84\% and 100\%). Consistent with these findings, the Variance Ratio (VR) test confirms that cumulative spread trajectories follow non-stationary random walks in 95\% to 100\% of the cases.

These results carry a direct economic implication for portfolio management. Within a risk-budgeting framework, out-of-sample return differentials across risk measures behave purely randomly without predictable patterns. Any temporary outperformance is therefore merely due to chance. Consequently, an investor cannot reliably predict ex ante when or which specific risk metric will outperform in the future, making these competing risk measures operationally equivalent.

\section{Conclusions}\label{conclusion}

This paper investigates the operational role of alternative reference risk measures within a risk-budgeting portfolio framework. By examining five diverse equity markets, we test whether the theoretical nuances of advanced risk metrics translate into structural allocation differences and exploitable out-of-sample performance.
Our empirical results demonstrate that while the choice of risk measure induces localized compositional shifts, the broader allocation profile remains remarkably stable. The risk-budgeting framework proves numerically stability across all candidate specifications, consistently preserving the relative ranking of assets regardless of the underlying risk measure. Moreover, while descriptive analyses reveal localized weight adjustments, particularly when comparing  standard deviation against asymmetric or non-parametric tail-risk metrics (such as Value-at-Risk, Expected Shortfall, and Expectiles), the overall portfolio architecture and relative asset rankings remain highly consistent.
Crucially, our forward-looking market experiments indicate that these structural allocation differences do not consistently translate into persistent or exploitable out-of-sample performance. By analyzing the differential returns between competing risk-measure portfolios, we show that the resulting differential portfolios follow a non-stationary random walk. 
Extending the analysis through randomized simulations over the unit simplex further validates these results, confirming that our findings are not merely artifacts of specific baseline target risk budget.

In conclusion, while alternative risk measures exhibit distinct theoretical properties that lead to in-sample differences in portfolio weights, these discrepancies become indistinguishable out-of-sample. Consequently, a practitioner allocating wealth under a risk-parity or risk-budgeting framework is indifferent to the choice of risk measure used to determine the allocation. 
\clearpage
\phantomsection
\addcontentsline{toc}{section}{Appendix} 
\markright{Appendix}                     

\newpage
\bibliographystyle{apalike} 
\bibliography{ref_bib}

\newpage
\section*{Appendix}\label{appendix3}
This appendix extends our empirical analysis to the remaining datasets introduced in the Subsection \ref{data}. In the main text, we focus on the S\&P and NIKKEI datasets due to their markedly different portfolio sizes. Here, we complete the investigation by reporting the results for the DAX, ESX and FTSE datasets. Examining these additional databases, which consider different numbers of constituent assets, further validates our findings. Overall, the results confirm that our main conclusions hold consistently regardless of portfolio dimensionality.

\subsection*{Numerical allocation stability: extended market results} \label{appendixA}

\begin{figure}[h!]
	\centering
	\begin{minipage}{0.48\textwidth}
		\centering
		\includegraphics[width=\textwidth]{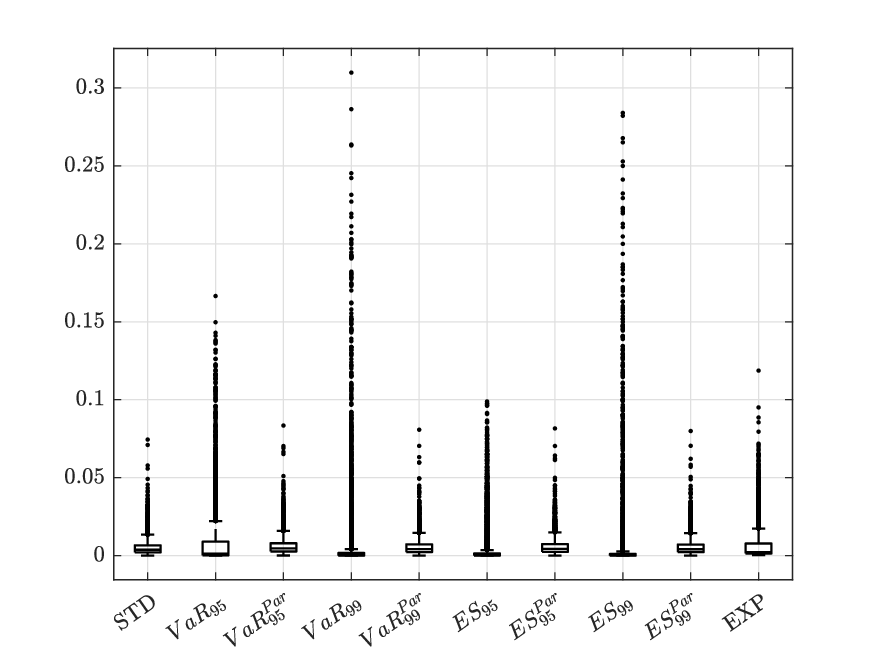}
	\end{minipage}%
	\hfill
	\begin{minipage}{0.48\textwidth}
		\centering
		\includegraphics[width=\textwidth]{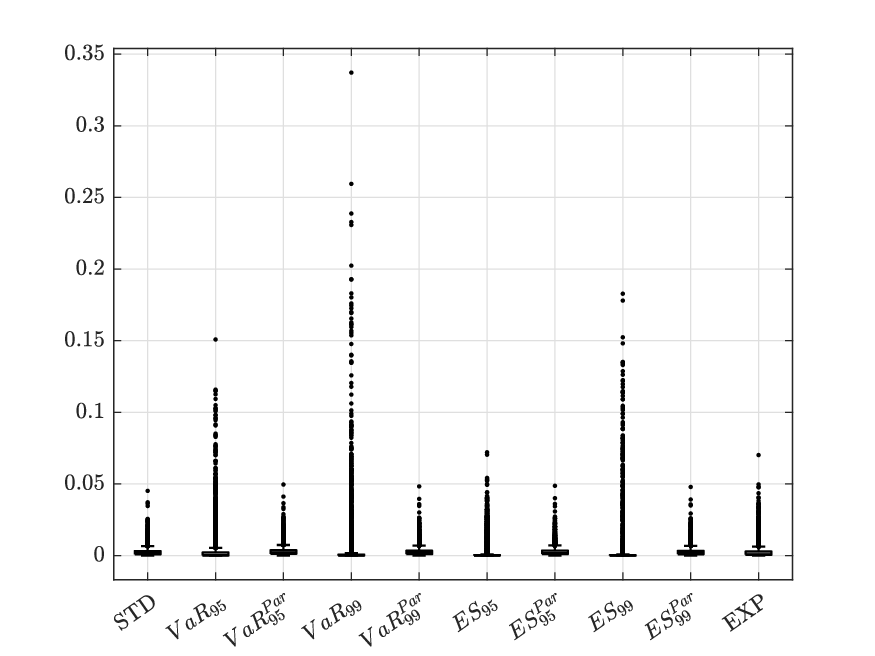}
	\end{minipage}
	\caption{Empirical distribution of daily $\ell_1$ stability metric across candidate risk measures for the DAX dataset ($N=17$) under estimation windows $w=120$ (left) and $w=240$ (right).}
	\label{figl1dax}
\end{figure}

\begin{figure}[htbp]
	\centering
	\begin{minipage}{0.48\textwidth}
		\centering
		\includegraphics[width=\textwidth]{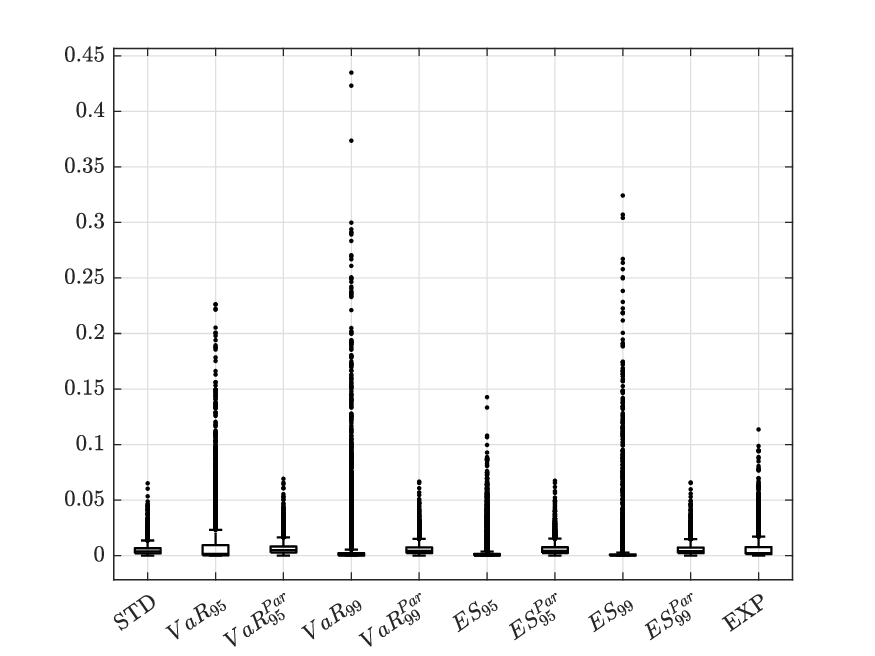}
	\end{minipage}%
	\hfill
	\begin{minipage}{0.48\textwidth}
		\centering
		\includegraphics[width=\textwidth]{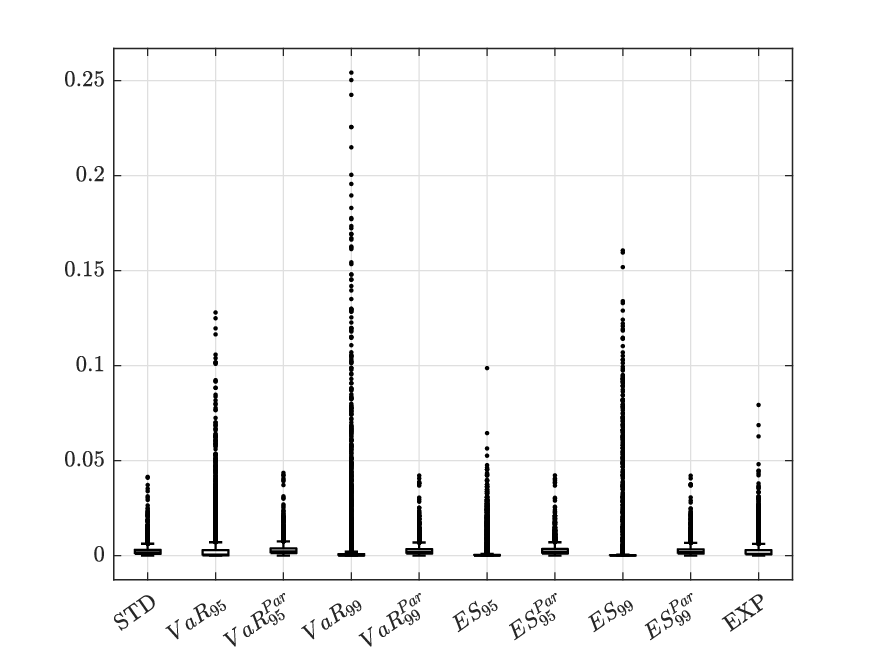}
	\end{minipage}
	\caption{Empirical distribution of daily $\ell_1$ stability metric across candidate risk measures for the ESX ($N=42$) under estimation windows $w=120$ (left) and $w=240$ (right).}
	\label{figl1esx}
\end{figure}

\begin{figure}[H]
	\centering
	\begin{minipage}{0.48\textwidth}
		\centering
		\includegraphics[width=\textwidth]{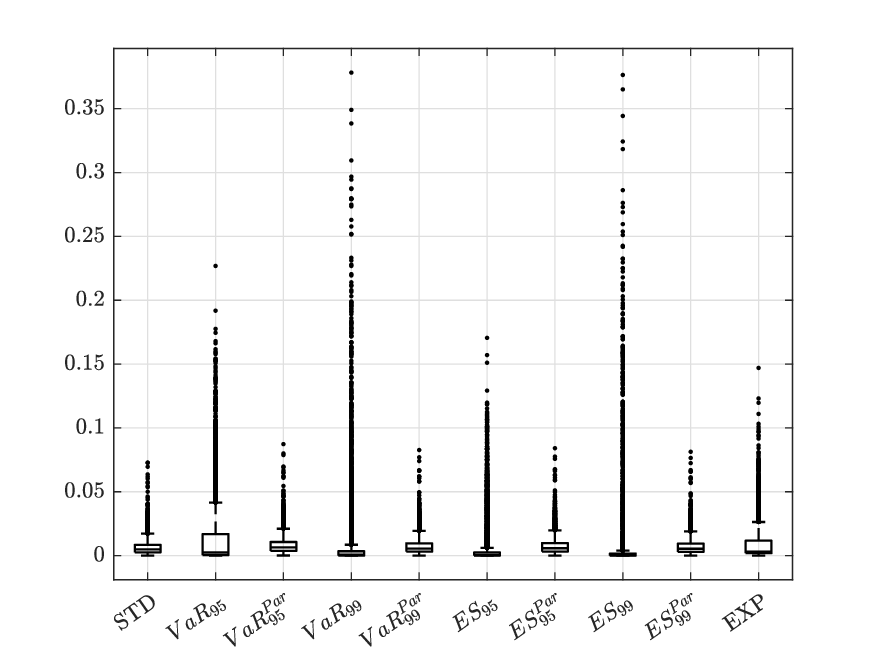}
	\end{minipage}%
	\hfill
	\begin{minipage}{0.48\textwidth}
		\centering
		\includegraphics[width=\textwidth]{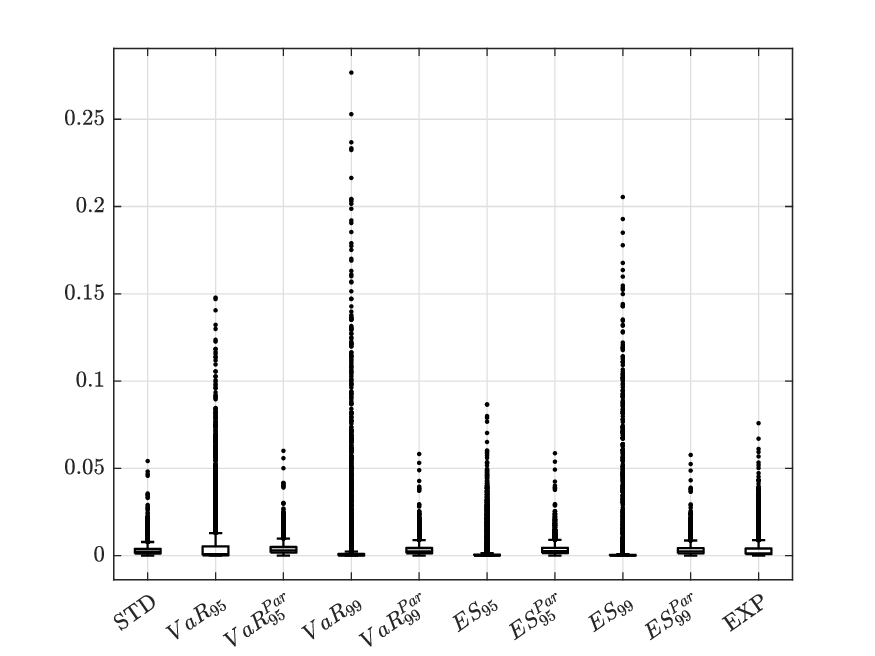}
	\end{minipage}
	\caption{Empirical distribution of daily $\ell_1$ stability metric across candidate risk measures for the FTSE dataset ($N=58$) under estimation windows $w=120$ (left) and $w=240$ (right).}
	\label{figl1ftse}
\end{figure}

In the following, we report the results of the empirical experiment presented in Subsection~\ref{exp1}. Specifically, Table~\ref{tabl1} displays the mean, standard deviation, and maximum values of the $\ell_1$-norm distance. Thus, we evaluate numerical allocation stability across risk measures as both the rolling window $w$ and the dataset vary. Consistent with our earlier findings, both Table~\ref{tabl1} and Figures~\ref{figl1dax}, \ref{figl1esx} and \ref{figl1ftse} confirm the patterns observed in the main text.

\begin{table}[h!]
	\centering
	\begin{threeparttable}
		\caption{Risk parity allocation stability}
		\label{tabl1}
		\footnotesize
		\setlength{\tabcolsep}{4.5pt} 
		\begin{tabular}{ll cccccccccc}
			\toprule
			& & $STD$ & $VaR_{95}$ & $VaR_{95}^{P}$ & $VaR_{99}$ & $VaR_{99}^{P}$ & $ES_{95}$ & $ES_{95}^{P}$ & $ES_{99}$ & $ES_{99}^{P}$ & $EXP_{95}$ \\
			\midrule
			\multicolumn{12}{l}{\textbf{DAX (N = 17)}} \\[3pt]
			$w = 120$ & Mean & 0.0051 & 0.0092 & 0.0062 & 0.0069 & 0.0056 & 0.0052 & 0.0058 & 0.0056 & 0.0055 & 0.0071 \\
			& Std & 0.0050 & 0.0185 & 0.0057 & 0.0248 & 0.0054 & 0.0127 & 0.0055 & 0.0233 & 0.0053 & 0.0106 \\
			& Max & 0.0744 & 0.1665 & 0.0834 & 0.3098 & 0.0807 & 0.0989 & 0.0816 & 0.2840 & 0.0799 & 0.1186 \\
			
			\addlinespace
			$w = 240$ & Mean & 0.0025 & 0.0046 & 0.0030 & 0.0040 & 0.0027 & 0.0024 & 0.0028 & 0.0026 & 0.0027 & 0.0033 \\
			& Std & 0.0028 & 0.0114 & 0.0031 & 0.0176 & 0.0030 & 0.0065 & 0.0030 & 0.0129 & 0.0029 & 0.0054 \\
			& Max & 0.0452 & 0.1508 & 0.0496 & 0.3371 & 0.0483 & 0.0721 & 0.0487 & 0.1828 & 0.0479 & 0.0702 \\
			
			\midrule
			\multicolumn{12}{l}{\textbf{ESX (N = 42)}} \\[3pt]
			$w = 120$ & Mean & 0.0051 & 0.0108 & 0.0064 & 0.0089 & 0.0057 & 0.0054 & 0.0059 & 0.0057 & 0.0056 & 0.0074 \\
			& Std & 0.0051 & 0.0232 & 0.0059 & 0.0305 & 0.0056 & 0.0133 & 0.0056 & 0.0240 & 0.0055 & 0.0113 \\
			& Max & 0.0651 & 0.2263 & 0.0692 & 0.4349 & 0.0666 & 0.1427 & 0.0674 & 0.3243 & 0.0658 & 0.1136 \\
			
			\addlinespace
			$w = 240$ & Mean & 0.0024 & 0.0047 & 0.0030 & 0.0044 & 0.0027 & 0.0024 & 0.0027 & 0.0026 & 0.0026 & 0.0033 \\
			& Std & 0.0028 & 0.0111 & 0.0031 & 0.0189 & 0.0030 & 0.0065 & 0.0030 & 0.0129 & 0.0030 & 0.0055 \\
			& Max & 0.0414 & 0.1279 & 0.0435 & 0.2542 & 0.0421 & 0.0987 & 0.0422 & 0.1606 & 0.0420 & 0.0793 \\
			
			\midrule
			\multicolumn{12}{l}{\textbf{FTSE (N = 58)}} \\[3pt]
			$w = 120$ & Mean & 0.0065 & 0.0145 & 0.0083 & 0.0112 & 0.0073 & 0.0072 & 0.0076 & 0.0078 & 0.0072 & 0.0097 \\
			& Std & 0.0061 & 0.0256 & 0.0071 & 0.0326 & 0.0067 & 0.0172 & 0.0068 & 0.0293 & 0.0066 & 0.0140 \\
			& Max & 0.0728 & 0.2269 & 0.0873 & 0.3782 & 0.0827 & 0.1705 & 0.0841 & 0.3764 & 0.0813 & 0.1470 \\
			
			\addlinespace
			$w = 240$ & Mean & 0.0031 & 0.0070 & 0.0039 & 0.0057 & 0.0034 & 0.0032 & 0.0035 & 0.0035 & 0.0034 & 0.0043 \\
			& Std & 0.0034 & 0.0151 & 0.0038 & 0.0215 & 0.0036 & 0.0085 & 0.0037 & 0.0164 & 0.0036 & 0.0068 \\
			& Max & 0.0542 & 0.1478 & 0.0600 & 0.2767 & 0.0582 & 0.0867 & 0.0586 & 0.2054 & 0.0577 & 0.0759 \\
			
			\bottomrule
		\end{tabular}
		\begin{tablenotes}
			\item This table presents summary statistics for portfolio allocation stability measured via the $\ell_1$ norm distance. Results are reported for DAX , ESX , and FTSE datasets across rolling estimation windows of $w = 120$ and $w = 240$ days. $\text{VaR}^{\text{P}}$ and $\text{ES}^{\text{P}}$ denote parametric Gaussian estimates, while unscripted metrics ($\text{VaR}$, $\text{ES}$, $\text{EXP}$) represent historical non-parametric kernel estimates.
		\end{tablenotes}
	\end{threeparttable}
\end{table}


\bigskip
\subsection*{Pairwise allocation stability: extended market results}
\label{appendixB}
The results of the experiment described in Subsection \ref{exp2} for the remaining datasets are reported below. Specifically, Tables \ref{tab_dax}, \ref{tab_esx} and \ref{tab_ftse} present the pairwise structural allocation ($\ell_1$) and asset ranking ($d_K$, $F_{\mathrm{norm}}$) distance statistics across pairs of risk measures. Once again, extending the analysis to additional datasets produces no relevant differences, confirming our general findings.

\begin{table}[H]
	\centering
	\begin{threeparttable}
		\caption{Portfolio allocation across alternative risk measures \\\textbf{DAX ($N=17$)}}
		\label{tab_dax}
		\begin{tabular}{l ccc c ccc}
			\toprule
			& \multicolumn{3}{c}{\textbf{Panel A:} $w=120$} && \multicolumn{3}{c}{\textbf{Panel B:} $w=240$} \\
			Pairwise Comparison & $\ell_1$ & $d_K$ & $F_{\mathrm{norm}}$ && $\ell_1$ & $d_K$ & $F_{\mathrm{norm}}$ \\
			\midrule
			$\text{STD}$ -- $\text{VaR}_{95}^P$ & 0.0262 & 0.0615 & 0.0199 && 0.0181 & 0.0453 & 0.0126 \\
			$\text{STD}$ -- $\text{VaR}_{95}$   & 0.0873 & 0.1697 & 0.0953 && 0.0705 & 0.1514 & 0.0766 \\
			$\text{STD}$ -- $\text{VaR}_{99}^P$ & 0.0184 & 0.0449 & 0.0127 && 0.0127 & 0.0323 & 0.0079 \\
			$\text{STD}$ -- $\text{VaR}_{99}$   & 0.1021 & 0.2028 & 0.1323 && 0.0852 & 0.1732 & 0.0996 \\
			$\text{STD}$ -- $\text{ES}_{95}^P$  & 0.0208 & 0.0501 & 0.0148 && 0.0144 & 0.0363 & 0.0093 \\
			$\text{STD}$ -- $\text{ES}_{95}$    & 0.0636 & 0.1366 & 0.0691 && 0.0480 & 0.1066 & 0.0453 \\
			$\text{STD}$ -- $\text{ES}_{99}^P$  & 0.0160 & 0.0396 & 0.0106 && 0.0111 & 0.0285 & 0.0068 \\
			$\text{STD}$ -- $\text{ES}_{99}$    & 0.1086 & 0.2075 & 0.1371 && 0.0875 & 0.1863 & 0.1133 \\
			$\text{STD}$ -- $\text{EXP}_{95}$   & 0.0613 & 0.1226 & 0.0575 && 0.0444 & 0.0976 & 0.0387 \\
			\addlinespace
			$\text{EXP}_{95}$ -- $\text{VaR}_{95}^P$ & 0.0484 & 0.0956 & 0.0380 && 0.0367 & 0.0799 & 0.0279 \\
			$\text{EXP}_{95}$ -- $\text{ES}_{95}^P$  & 0.0503 & 0.0983 & 0.0398 && 0.0377 & 0.0816 & 0.0291 \\
			$\text{EXP}_{95}$ -- $\text{VaR}_{99}^P$ & 0.0513 & 0.1000 & 0.0410 && 0.0383 & 0.0828 & 0.0298 \\
			$\text{EXP}_{95}$ -- $\text{ES}_{99}^P$  & 0.0524 & 0.1019 & 0.0424 && 0.0389 & 0.0840 & 0.0305 \\
			$\text{EXP}_{95}$ -- $\text{ES}_{95}$    & 0.0443 & 0.0906 & 0.0360 && 0.0342 & 0.0728 & 0.0257 \\
			$\text{EXP}_{95}$ -- $\text{VaR}_{95}$    & 0.0602 & 0.1159 & 0.0545 && 0.0511 & 0.1054 & 0.0443 \\
			$\text{EXP}_{95}$ -- $\text{VaR}_{99}$    & 0.0957 & 0.1874 & 0.1173 && 0.0823 & 0.1629 & 0.0896 \\
			$\text{EXP}_{95}$ -- $\text{ES}_{99}$    & 0.1110 & 0.2098 & 0.1380 && 0.0933 & 0.1981 & 0.1236 \\
			\bottomrule
		\end{tabular}
		\begin{tablenotes}
			\footnotesize
			\item This table presents pairwise structural allocation and asset ranking distance statistics for the DAX dataset ($N=17$) across rolling estimation windows of $w=120$ (Panel A) and $w=240$ days (Panel B). $\ell_1$ denotes the absolute weight distance, $d_K$ represents the normalized Kendall rank distance, and $F_{\mathrm{norm}}$ measures the normalized Spearman distance. $\text{VaR}^P$ and $\text{ES}^P$ denote parametric Gaussian estimates, while unscripted metrics ($\text{VaR}$, $\text{ES}$, $\text{EXP}$) represent historical non-parametric kernel estimates. Lower metric values represent higher compositional similarity and ordinal ranking consistency between competing risk-budgeted portfolios.
		\end{tablenotes}
	\end{threeparttable}
\end{table}
\begin{table}[H]
	\centering
	\begin{threeparttable}
		\caption{Portfolio allocation across alternative risk measures \\\textbf{ESX ($N=42$)}}
		\label{tab_esx}
		\begin{tabular}{l ccc c ccc}
			\toprule
			& \multicolumn{3}{c}{\textbf{Panel A:} $w=120$} && \multicolumn{3}{c}{\textbf{Panel B:} $w=240$} \\
			Pairwise Comparison & $\ell_1$ & $d_K$ & $F_{\mathrm{norm}}$ && $\ell_1$ & $d_K$ & $F_{\mathrm{norm}}$ \\
			\midrule
			$\text{STD}$ -- $\text{VaR}_{95}^P$ & 0.0278 & 0.0648 & 0.0168 && 0.0184 & 0.0481 & 0.0103 \\
			$\text{STD}$ -- $\text{VaR}_{95}$   & 0.0925 & 0.1779 & 0.0940 && 0.0749 & 0.1627 & 0.0804 \\
			$\text{STD}$ -- $\text{VaR}_{99}^P$ & 0.0194 & 0.0462 & 0.0095 && 0.0129 & 0.0340 & 0.0058 \\
			$\text{STD}$ -- $\text{VaR}_{99}$   & 0.1106 & 0.2096 & 0.1265 && 0.1036 & 0.2052 & 0.1223 \\
			$\text{STD}$ -- $\text{ES}_{95}^P$  & 0.0219 & 0.0520 & 0.0116 && 0.0146 & 0.0384 & 0.0071 \\
			$\text{STD}$ -- $\text{ES}_{95}$    & 0.0685 & 0.1448 & 0.0654 && 0.0478 & 0.1194 & 0.0455 \\
			$\text{STD}$ -- $\text{ES}_{99}^P$  & 0.0168 & 0.0404 & 0.0076 && 0.0112 & 0.0297 & 0.0047 \\
			$\text{STD}$ -- $\text{ES}_{99}$    & 0.1151 & 0.2144 & 0.1315 && 0.0910 & 0.2012 & 0.1168 \\
			$\text{STD}$ -- $\text{EXP}_{95}$   & 0.0651 & 0.1326 & 0.0572 && 0.0436 & 0.1045 & 0.0370 \\
			\addlinespace
			$\text{EXP}_{95}$ -- $\text{VaR}_{95}^P$ & 0.0518 & 0.1057 & 0.0380 && 0.0367 & 0.0897 & 0.0283 \\
			$\text{EXP}_{95}$ -- $\text{ES}_{95}^P$  & 0.0538 & 0.1087 & 0.0400 && 0.0375 & 0.0910 & 0.0290 \\
			$\text{EXP}_{95}$ -- $\text{VaR}_{99}^P$ & 0.0548 & 0.1105 & 0.0412 && 0.0380 & 0.0919 & 0.0295 \\
			$\text{EXP}_{95}$ -- $\text{ES}_{99}^P$  & 0.0559 & 0.1126 & 0.0427 && 0.0386 & 0.0929 & 0.0301 \\
			$\text{EXP}_{95}$ -- $\text{ES}_{95}$    & 0.0446 & 0.0878 & 0.0271 && 0.0308 & 0.0765 & 0.0210 \\
			$\text{EXP}_{95}$ -- $\text{VaR}_{95}$    & 0.0682 & 0.1246 & 0.0530 && 0.0600 & 0.1218 & 0.0499 \\
			$\text{EXP}_{95}$ -- $\text{VaR}_{99}$    & 0.1003 & 0.1789 & 0.0991 && 0.0986 & 0.1931 & 0.1124 \\
			$\text{EXP}_{95}$ -- $\text{ES}_{99}$    & 0.1126 & 0.2033 & 0.1218 && 0.0920 & 0.2006 & 0.1177 \\
			\bottomrule
		\end{tabular}
		\begin{tablenotes}
			\footnotesize
			\item This table presents pairwise structural allocation and asset ranking distance statistics for the EURO STOXX 50 dataset ($N=42$) across rolling estimation windows of $w=120$ (Panel A) and $w=240$ days (Panel B). $\ell_1$ denotes the absolute weight distance, $d_K$ represents the normalized Kendall rank distance, and $F_{\mathrm{norm}}$ measures the normalized Spearman distance. $\text{VaR}^P$ and $\text{ES}^P$ denote parametric Gaussian estimates, while unscripted metrics ($\text{VaR}$, $\text{ES}$, $\text{EXP}$) represent historical non-parametric kernel estimates. Lower metric values represent higher compositional similarity and ordinal ranking consistency between competing risk-budgeted portfolios.
		\end{tablenotes}
	\end{threeparttable}
\end{table}
\begin{table}[H]
	\centering
	\begin{threeparttable}
		\caption{Portfolio allocation across alternative risk measures \\\textbf{FTSE 100 ($N=58$)}}
		\label{tab_ftse}
		\begin{tabular}{l ccc c ccc}
			\toprule
			& \multicolumn{3}{c}{\textbf{Panel A:} $w=120$} && \multicolumn{3}{c}{\textbf{Panel B:} $w=240$} \\
			Pairwise Comparison & $\ell_1$ & $d_K$ & $F_{\mathrm{norm}}$ && $\ell_1$ & $d_K$ & $F_{\mathrm{norm}}$ \\
			\midrule
			$\text{STD}$ -- $\text{VaR}_{95}^P$ & 0.0339 & 0.0695 & 0.0181 && 0.0222 & 0.0526 & 0.0120 \\
			$\text{STD}$ -- $\text{VaR}_{95}$   & 0.1209 & 0.1980 & 0.1116 && 0.0973 & 0.1870 & 0.1001 \\
			$\text{STD}$ -- $\text{VaR}_{99}^P$ & 0.0236 & 0.0498 & 0.0101 && 0.0156 & 0.0376 & 0.0068 \\
			$\text{STD}$ -- $\text{VaR}_{99}$   & 0.1362 & 0.2095 & 0.1238 && 0.1207 & 0.2013 & 0.1142 \\
			$\text{STD}$ -- $\text{ES}_{95}^P$  & 0.0267 & 0.0560 & 0.0124 && 0.0176 & 0.0423 & 0.0083 \\
			$\text{STD}$ -- $\text{ES}_{95}$    & 0.0904 & 0.1560 & 0.0733 && 0.0636 & 0.1298 & 0.0530 \\
			$\text{STD}$ -- $\text{ES}_{99}^P$  & 0.0205 & 0.0436 & 0.0080 && 0.0135 & 0.0329 & 0.0054 \\
			$\text{STD}$ -- $\text{ES}_{99}$    & 0.1412 & 0.2178 & 0.1303 && 0.1150 & 0.2092 & 0.1211 \\
			$\text{STD}$ -- $\text{EXP}_{95}$   & 0.0843 & 0.1453 & 0.0657 && 0.0560 & 0.1158 & 0.0447 \\
			\addlinespace
			$\text{EXP}_{95}$ -- $\text{VaR}_{95}^P$ & 0.0675 & 0.1126 & 0.0407 && 0.0470 & 0.0952 & 0.0300 \\
			$\text{EXP}_{95}$ -- $\text{ES}_{95}^P$  & 0.0701 & 0.1166 & 0.0436 && 0.0482 & 0.0974 & 0.0315 \\
			$\text{EXP}_{95}$ -- $\text{VaR}_{99}^P$ & 0.0714 & 0.1189 & 0.0452 && 0.0489 & 0.0987 & 0.0324 \\
			$\text{EXP}_{95}$ -- $\text{ES}_{99}^P$  & 0.0728 & 0.1214 & 0.0471 && 0.0496 & 0.1003 & 0.0335 \\
			$\text{EXP}_{95}$ -- $\text{ES}_{95}$    & 0.0553 & 0.0921 & 0.0280 && 0.0420 & 0.0830 & 0.0234 \\
			$\text{EXP}_{95}$ -- $\text{VaR}_{95}$    & 0.0902 & 0.1409 & 0.0646 && 0.0759 & 0.1394 & 0.0606 \\
			$\text{EXP}_{95}$ -- $\text{VaR}_{99}$    & 0.1172 & 0.1747 & 0.0907 && 0.1130 & 0.1882 & 0.1028 \\
			$\text{EXP}_{95}$ -- $\text{ES}_{99}$    & 0.1316 & 0.2005 & 0.1133 && 0.1160 & 0.2084 & 0.1205 \\
			\bottomrule
		\end{tabular}
		\begin{tablenotes}
			\footnotesize
			\item This table presents pairwise structural allocation and asset ranking distance statistics for the FTSE 100 dataset ($N=58$) across rolling estimation windows of $w=120$ (Panel A) and $w=240$ days (Panel B). $\ell_1$ denotes the absolute weight distance, $d_K$ represents the normalized Kendall rank distance, and $F_{\mathrm{norm}}$ measures the normalized Spearman distance. $\text{VaR}^P$ and $\text{ES}^P$ denote parametric Gaussian estimates, while unscripted metrics ($\text{VaR}$, $\text{ES}$, $\text{EXP}$) represent historical non-parametric kernel estimates. Lower metric values represent higher compositional similarity and ordinal ranking consistency between competing risk-budgeted portfolios.
		\end{tablenotes}
	\end{threeparttable}
\end{table}

\subsection*{Out-of-sample performance: extended market results}
\label{appendixC}
In order to validate the findings of Subsection~\ref{exp3}, we report the results for the remaining datasets below. Specifically, Tables~\ref{tab_daxrw_nonpar}, \ref{tab_esxrw_nonpar} and \ref{tab_ftserw_nonpar} present the out-of-sample performance differentials across competing risk measures, confirming the consistency of our main results. Overall, this supplementary evidence further supports that alternative risk measures yield qualitatively equivalent portfolio allocations under risk parity.
\begin{table}[H]
	\centering
	\caption{Out-of-sample performance differentials across competing risk measures \\ 
		\textbf{DAX ($N=17$)}}
	\label{tab_daxrw_nonpar}
	\small
	\begin{tabular}{lccccc}
		\toprule
		\textbf{Portfolio} & \textbf{ADF} & \textbf{PP} & \textbf{KPSS} & \textbf{VR} & \textbf{$t$-test} \\
		\midrule
		\multicolumn{6}{c}{\textbf{Panel A:} $w = 120$ } \\
		\midrule
		$\text{STD}$--$\text{VaR}_{95}$ & -0.948 (0.762) & -0.915 (0.777) & 61.943 (0.010) & 0.772 (0.440) & -1.030 (0.303) \\
		$\text{STD}$--$\text{VaR}_{99}$ & -1.344 (0.587) & -1.332 (0.592) & 39.957 (0.010) & 0.239 (0.811) & 0.197 (0.844) \\
		$\text{STD}$--$\text{ES}_{95}$  & -0.896 (0.786) & -0.873 (0.796) & 81.180 (0.010) & 0.923 (0.356) & 1.233 (0.218) \\
		$\text{STD}$--$\text{ES}_{99}$  & -1.500 (0.518) & -1.503 (0.517) & 16.006 (0.010) & 0.096 (0.924) & 0.830 (0.406) \\
		$\text{STD}$--$\text{EXP}_{95}$ & -1.567 (0.488) & -1.532 (0.504) & 88.357 (0.010) & 0.861 (0.389) & 0.067 (0.946) \\
		$\text{VaR}_{95}$--$\text{VaR}_{99}$ & -0.941 (0.765) & -0.933 (0.769) & 24.356 (0.010) & 0.114 (0.909) & 0.785 (0.433) \\
		$\text{VaR}_{95}$--$\text{ES}_{95}$  & -0.520 (0.884) & -0.508 (0.886) & 11.413 (0.010) & 0.415 (0.678) & 1.795 (0.073) \\
		$\text{VaR}_{95}$--$\text{ES}_{99}$  & -1.033 (0.725) & -1.044 (0.720) & 19.470 (0.010) & -0.171 (0.864) & 1.183 (0.237) \\
		$\text{VaR}_{95}$--$\text{EXP}_{95}$ & -0.615 (0.864) & -0.598 (0.868) & 25.508 (0.010) & 0.479 (0.632) & 1.501 (0.133) \\
		$\text{VaR}_{99}$--$\text{ES}_{95}$  & -2.386 (0.146) & -2.423 (0.136) & 56.984 (0.010) & -0.247 (0.805) & 0.688 (0.492) \\
		$\text{VaR}_{99}$--$\text{ES}_{99}$  & -2.411 (0.139) & -2.414 (0.138) & 42.559 (0.010) & 0.503 (0.615) & 0.727 (0.467) \\
		$\text{VaR}_{99}$--$\text{EXP}_{95}$ & -1.549 (0.496) & -1.547 (0.497) & 45.746 (0.010) & 0.018 (0.986) & -0.155 (0.877) \\
		$\text{ES}_{95}$--$\text{ES}_{99}$    & -2.495 (0.117) & -2.480 (0.121) & 52.449 (0.010) & 0.290 (0.772) & 0.234 (0.815) \\
		$\text{ES}_{95}$--$\text{EXP}_{95}$  & -0.695 (0.846) & -0.688 (0.847) & 13.330 (0.010) & 0.466 (0.641) & -1.608 (0.108) \\
		$\text{ES}_{99}$--$\text{EXP}_{95}$  & -1.544 (0.498) & -1.552 (0.495) & 43.582 (0.010) & 0.045 (0.964) & -0.773 (0.439) \\
		\midrule
		\multicolumn{6}{c}{\textbf{Panel B:} $w = 240$ } \\
		\midrule
		$\text{STD}$--$\text{VaR}_{95}$ & -0.928 (0.771) & -0.841 (0.806) & 23.965 (0.010) & 1.234 (0.217) & -0.728 (0.467) \\
		$\text{STD}$--$\text{VaR}_{99}$ & -0.816 (0.813) & -0.791 (0.821) & 49.914 (0.010) & 0.776 (0.438) & 1.188 (0.235) \\
		$\text{STD}$--$\text{ES}_{95}$  & -0.483 (0.891) & -0.466 (0.894) & 98.828 (0.010) & 0.647 (0.518) & 1.135 (0.257) \\
		$\text{STD}$--$\text{ES}_{99}$  & -1.738 (0.412) & -1.590 (0.478) & 7.268 (0.010) & 1.626 (0.104) & 0.875 (0.382) \\
		$\text{STD}$--$\text{EXP}_{95}$ & -1.405 (0.560) & -1.376 (0.573) & 79.401 (0.010) & 0.475 (0.635) & -0.569 (0.569) \\
		$\text{VaR}_{95}$--$\text{VaR}_{99}$ & -0.419 (0.903) & -0.314 (0.920) & 39.925 (0.010) & 2.088 (0.037) & 1.321 (0.187) \\
		$\text{VaR}_{95}$--$\text{ES}_{95}$  & 0.063 (0.963) & 0.128 (0.968) & 78.933 (0.010) & 0.824 (0.410) & 1.335 (0.182) \\
		$\text{VaR}_{95}$--$\text{ES}_{99}$  & -0.957 (0.758) & -0.813 (0.814) & 12.371 (0.010) & 1.423 (0.155) & 0.979 (0.328) \\
		$\text{VaR}_{95}$--$\text{EXP}_{95}$ & -1.195 (0.653) & -1.157 (0.670) & 75.049 (0.010) & 0.445 (0.656) & 0.460 (0.645) \\
		$\text{VaR}_{99}$--$\text{ES}_{95}$  & -1.576 (0.484) & -1.563 (0.490) & 17.758 (0.010) & 0.316 (0.752) & -0.755 (0.451) \\
		$\text{VaR}_{99}$--$\text{ES}_{99}$  & -1.573 (0.485) & -1.550 (0.496) & 62.754 (0.010) & 0.580 (0.562) & -0.297 (0.766) \\
		$\text{VaR}_{99}$--$\text{EXP}_{95}$ & -0.449 (0.898) & -0.419 (0.903) & 11.879 (0.010) & 0.656 (0.512) & -1.507 (0.132) \\
		$\text{ES}_{95}$--$\text{ES}_{99}$    & -1.761 (0.402) & -1.662 (0.446) & 80.663 (0.010) & 2.001 (0.045) & 0.351 (0.726) \\
		$\text{ES}_{95}$--$\text{EXP}_{95}$  & 1.027 (0.996) & 1.106 (0.997) & 70.937 (0.010) & 1.216 (0.224) & -2.422 (0.015) \\
		$\text{ES}_{99}$--$\text{EXP}_{95}$  & -1.051 (0.717) & -0.886 (0.790) & 46.646 (0.010) & 1.974 (0.048) & -1.085 (0.278) \\
		\bottomrule
	\end{tabular}
	\begin{minipage}{\textwidth}
		\vspace{1ex}
		\footnotesize Test statistics are reported with $p$-values in parentheses. ADF, PP, KPSS, and Variance Ratio (VR) tests are performed on cumulative portfolio returns $P_t^{\alpha-\beta}$. ADF and PP test $H_0$ of a unit root vs. trend-stationarity. KPSS tests $H_0$ of trend-stationarity. VR tests $H_0$ of a random walk with heteroskedasticity robustness. Student's $t$-test is performed on daily returns $r_t^{\alpha-\beta}$, testing $H_0: \mu = 0$ (zero mean excess return).
	\end{minipage}
\end{table}

\begin{table}[H]
	\centering
	\caption{Out-of-sample performance differentials across competing risk measures \\ 
		\textbf{ESX ($N=42$)}}
	\label{tab_esxrw_nonpar}
	\small
	\begin{tabular}{lccccc}
		\toprule
		\textbf{Portfolio} & \textbf{ADF} & \textbf{PP} & \textbf{KPSS} & \textbf{VR} & \textbf{$t$-test} \\
		\midrule
		\multicolumn{6}{c}{\textbf{Panel A:} $w = 120$ } \\
		\midrule
		$\text{STD}$--$\text{VaR}_{95}$ & -0.265 (0.927) & -0.169 (0.940) & 61.624 (0.010) & 1.362 (0.173) & 2.090 (0.037) \\
		$\text{STD}$--$\text{VaR}_{99}$ & -1.673 (0.441) & -1.594 (0.476) & 106.519 (0.010) & 1.980 (0.048) & 0.009 (0.993) \\
		$\text{STD}$--$\text{ES}_{95}$  & -1.941 (0.323) & -1.913 (0.335) & 75.065 (0.010) & -0.611 (0.542) & 1.612 (0.107) \\
		$\text{STD}$--$\text{ES}_{99}$  & -1.959 (0.315) & -1.966 (0.312) & 14.485 (0.010) & -0.124 (0.902) & 1.193 (0.233) \\
		$\text{STD}$--$\text{EXP}_{95}$ & -2.173 (0.220) & -2.130 (0.239) & 30.912 (0.010) & 0.300 (0.764) & 1.378 (0.168) \\
		$\text{VaR}_{95}$--$\text{VaR}_{99}$ & 0.200 (0.973) & 0.302 (0.978) & 95.026 (0.010) & 1.329 (0.184) & -1.289 (0.198) \\
		$\text{VaR}_{95}$--$\text{ES}_{95}$  & -0.302 (0.922) & -0.226 (0.932) & 85.391 (0.010) & 0.935 (0.350) & -0.893 (0.372) \\
		$\text{VaR}_{95}$--$\text{ES}_{99}$  & -2.068 (0.266) & -2.041 (0.278) & 35.989 (0.010) & 0.480 (0.631) & -0.268 (0.788) \\
		$\text{VaR}_{95}$--$\text{EXP}_{95}$ & 1.374 (0.999) & 1.545 (0.999) & 83.187 (0.010) & 1.339 (0.180) & -1.367 (0.172) \\
		$\text{VaR}_{99}$--$\text{ES}_{95}$  & -0.678 (0.850) & -0.521 (0.884) & 89.054 (0.010) & 2.144 (0.032) & 1.132 (0.257) \\
		$\text{VaR}_{99}$--$\text{ES}_{99}$  & -0.635 (0.860) & -0.559 (0.876) & 66.832 (0.010) & 1.070 (0.285) & 1.195 (0.232) \\
		$\text{VaR}_{99}$--$\text{EXP}_{95}$ & -1.176 (0.661) & -1.084 (0.702) & 91.611 (0.010) & 1.462 (0.144) & 0.830 (0.406) \\
		$\text{ES}_{95}$--$\text{ES}_{99}$    & -2.153 (0.229) & -2.109 (0.248) & 25.072 (0.010) & 0.633 (0.526) & 0.359 (0.720) \\
		$\text{ES}_{95}$--$\text{EXP}_{95}$  & -2.187 (0.214) & -2.171 (0.221) & 46.164 (0.010) & 0.183 (0.854) & -0.249 (0.803) \\
		$\text{ES}_{99}$--$\text{EXP}_{95}$  & -2.379 (0.148) & -2.344 (0.159) & 12.965 (0.010) & 0.523 (0.601) & -0.387 (0.698) \\
		\midrule
		\multicolumn{6}{c}{\textbf{Panel B:} $w = 240$ } \\
		\midrule
		$\text{STD}$--$\text{VaR}_{95}$ & -1.039 (0.722) & -0.985 (0.746) & 31.119 (0.010) & 0.964 (0.335) & -0.519 (0.604) \\
		$\text{STD}$--$\text{VaR}_{99}$ & -1.001 (0.739) & -1.024 (0.729) & 95.868 (0.010) & -0.695 (0.487) & 0.572 (0.568) \\
		$\text{STD}$--$\text{ES}_{95}$  & -1.664 (0.445) & -1.701 (0.429) & 25.100 (0.010) & -1.805 (0.071) & 1.187 (0.235) \\
		$\text{STD}$--$\text{ES}_{99}$  & -2.098 (0.253) & -2.026 (0.285) & 28.365 (0.010) & 1.554 (0.120) & 0.233 (0.816) \\
		$\text{STD}$--$\text{EXP}_{95}$ & -2.623 (0.089) & -2.660 (0.081) & 41.960 (0.010) & -1.026 (0.305) & 0.599 (0.549) \\
		$\text{VaR}_{95}$--$\text{VaR}_{99}$ & -0.780 (0.824) & -0.772 (0.826) & 78.651 (0.010) & 0.142 (0.887) & 0.707 (0.480) \\
		$\text{VaR}_{95}$--$\text{ES}_{95}$  & -0.608 (0.866) & -0.629 (0.861) & 27.616 (0.010) & -0.523 (0.601) & 1.114 (0.265) \\
		$\text{VaR}_{95}$--$\text{ES}_{99}$  & -1.706 (0.427) & -1.611 (0.469) & 29.881 (0.010) & 1.554 (0.120) & 0.457 (0.648) \\
		$\text{VaR}_{95}$--$\text{EXP}_{95}$ & -1.016 (0.732) & -1.077 (0.705) & 20.108 (0.010) & -1.027 (0.305) & 0.936 (0.350) \\
		$\text{VaR}_{99}$--$\text{ES}_{95}$  & -1.106 (0.692) & -1.106 (0.692) & 104.386 (0.010) & 0.007 (0.994) & -0.131 (0.895) \\
		$\text{VaR}_{99}$--$\text{ES}_{99}$  & -1.118 (0.687) & -1.120 (0.686) & 74.208 (0.010) & -0.108 (0.914) & -0.351 (0.726) \\
		$\text{VaR}_{99}$--$\text{EXP}_{95}$ & -0.868 (0.798) & -0.854 (0.803) & 98.782 (0.010) & 0.487 (0.626) & -0.376 (0.707) \\
		$\text{ES}_{95}$--$\text{ES}_{99}$    & -1.686 (0.435) & -1.637 (0.457) & 24.159 (0.010) & 1.593 (0.111) & -0.357 (0.721) \\
		$\text{ES}_{95}$--$\text{EXP}_{95}$  & -0.624 (0.862) & -0.604 (0.867) & 52.735 (0.010) & 0.917 (0.359) & -0.983 (0.326) \\
		$\text{ES}_{99}$--$\text{EXP}_{95}$  & -2.074 (0.264) & -1.983 (0.304) & 37.308 (0.010) & 1.965 (0.049) & 0.056 (0.956) \\
		\bottomrule
	\end{tabular}
	\begin{minipage}{\textwidth}
		\vspace{1ex}
		\footnotesize Test statistics are reported with $p$-values in parentheses. ADF, PP, KPSS, and Variance Ratio (VR) tests are performed on cumulative portfolio returns $P_t^{\alpha-\beta}$. ADF and PP test $H_0$ of a unit root vs. trend-stationarity. KPSS tests $H_0$ of trend-stationarity. VR tests $H_0$ of a random walk with heteroskedasticity robustness. Student's $t$-test is performed on daily returns $r_t^{\alpha-\beta}$, testing $H_0: \mu = 0$ (zero mean excess return).
	\end{minipage}
\end{table}
\begin{table}[H]
	\centering
	\caption{Out-of-sample performance differentials across competing risk measures \\ 
		\textbf{FTSE ($N=58$)}}
	\label{tab_ftserw_nonpar}
	\small
	\begin{tabular}{lccccc}
		\toprule
		\textbf{Portfolio} & \textbf{ADF} & \textbf{PP} & \textbf{KPSS} & \textbf{VR} & \textbf{$t$-test} \\
		\midrule
		\multicolumn{6}{c}{\textbf{Panel A:} $w = 120$ } \\
		\midrule
		$\text{STD}$--$\text{VaR}_{95}$ & -1.839 (0.368) & -1.897 (0.342) & 73.612 (0.010) & -0.658 (0.511) & -0.361 (0.718) \\
		$\text{STD}$--$\text{VaR}_{99}$ & -1.374 (0.574) & -1.408 (0.559) & 66.835 (0.010) & -0.818 (0.413) & -0.781 (0.435) \\
		$\text{STD}$--$\text{ES}_{95}$  & -2.542 (0.106) & -2.571 (0.099) & 55.516 (0.010) & -0.145 (0.885) & 0.440 (0.660) \\
		$\text{STD}$--$\text{ES}_{99}$  & -2.668 (0.080) & -2.673 (0.079) & 29.052 (0.010) & 0.104 (0.917) & 0.504 (0.614) \\
		$\text{STD}$--$\text{EXP}_{95}$ & -2.374 (0.149) & -2.346 (0.158) & 70.727 (0.010) & 0.344 (0.731) & 0.501 (0.616) \\
		$\text{VaR}_{95}$--$\text{VaR}_{99}$ & -3.020 (0.033) & -3.063 (0.030) & 13.145 (0.010) & -1.118 (0.263) & -0.364 (0.716) \\
		$\text{VaR}_{95}$--$\text{ES}_{95}$  & -1.696 (0.431) & -1.777 (0.395) & 21.797 (0.010) & -0.530 (0.596) & 0.650 (0.515) \\
		$\text{VaR}_{95}$--$\text{ES}_{99}$  & -2.165 (0.223) & -2.216 (0.201) & 24.526 (0.010) & -0.020 (0.984) & 0.585 (0.558) \\
		$\text{VaR}_{95}$--$\text{EXP}_{95}$ & -1.140 (0.677) & -1.229 (0.638) & 21.590 (0.010) & -0.238 (0.812) & 0.900 (0.368) \\
		$\text{VaR}_{99}$--$\text{ES}_{95}$  & -0.918 (0.776) & -0.990 (0.744) & 34.938 (0.010) & -1.505 (0.132) & 1.378 (0.168) \\
		$\text{VaR}_{99}$--$\text{ES}_{99}$  & -1.760 (0.403) & -1.757 (0.404) & 31.182 (0.010) & 0.284 (0.776) & 1.204 (0.229) \\
		$\text{VaR}_{99}$--$\text{EXP}_{95}$ & -0.964 (0.755) & -1.003 (0.738) & 28.761 (0.010) & -0.750 (0.453) & 1.216 (0.224) \\
		$\text{ES}_{95}$--$\text{ES}_{99}$    & -2.692 (0.076) & -2.676 (0.078) & 20.658 (0.010) & 0.099 (0.921) & 0.315 (0.753) \\
		$\text{ES}_{95}$--$\text{EXP}_{95}$  & -3.374 (0.012) & -3.226 (0.019) & 20.964 (0.010) & 0.903 (0.367) & 0.081 (0.936) \\
		$\text{ES}_{99}$--$\text{EXP}_{95}$  & -2.757 (0.065) & -2.740 (0.068) & 21.048 (0.010) & 0.205 (0.838) & -0.229 (0.819) \\
		\midrule
		\multicolumn{6}{c}{\textbf{Panel B:} $w = 240$ } \\
		\midrule
		$\text{STD}$--$\text{VaR}_{95}$ & -1.690 (0.434) & -1.598 (0.475) & 32.103 (0.010) & 1.915 (0.056) & -0.562 (0.574) \\
		$\text{STD}$--$\text{VaR}_{99}$ & -1.786 (0.391) & -1.828 (0.372) & 58.843 (0.010) & -0.498 (0.619) & -0.564 (0.573) \\
		$\text{STD}$--$\text{ES}_{95}$  & -2.006 (0.294) & -1.975 (0.308) & 60.657 (0.010) & 0.156 (0.876) & 0.706 (0.480) \\
		$\text{STD}$--$\text{ES}_{99}$  & -1.252 (0.628) & -1.235 (0.635) & 77.395 (0.010) & 0.317 (0.752) & -0.335 (0.738) \\
		$\text{STD}$--$\text{EXP}_{95}$ & -1.209 (0.647) & -1.159 (0.669) & 58.048 (0.010) & 0.383 (0.702) & 0.940 (0.347) \\
		$\text{VaR}_{95}$--$\text{VaR}_{99}$ & -2.937 (0.041) & -2.849 (0.052) & 56.588 (0.010) & 0.846 (0.398) & -0.115 (0.909) \\
		$\text{VaR}_{95}$--$\text{ES}_{95}$  & -1.660 (0.447) & -1.566 (0.489) & 47.405 (0.010) & 1.455 (0.146) & 0.900 (0.368) \\
		$\text{VaR}_{95}$--$\text{ES}_{99}$  & -2.674 (0.079) & -2.587 (0.096) & 81.713 (0.010) & 0.990 (0.322) & 0.058 (0.953) \\
		$\text{VaR}_{95}$--$\text{EXP}_{95}$ & -1.055 (0.715) & -0.931 (0.770) & 22.757 (0.010) & 1.503 (0.133) & 1.282 (0.200) \\
		$\text{VaR}_{99}$--$\text{ES}_{95}$  & -1.490 (0.522) & -1.483 (0.525) & 34.734 (0.010) & 0.264 (0.792) & 1.081 (0.280) \\
		$\text{VaR}_{99}$--$\text{ES}_{99}$  & -2.478 (0.121) & -2.448 (0.129) & 27.785 (0.010) & 0.445 (0.656) & 0.190 (0.849) \\
		$\text{VaR}_{99}$--$\text{EXP}_{95}$ & -1.154 (0.671) & -1.127 (0.683) & 73.880 (0.010) & 0.545 (0.586) & 1.070 (0.285) \\
		$\text{ES}_{95}$--$\text{ES}_{99}$    & -0.746 (0.833) & -0.719 (0.839) & 63.933 (0.010) & 0.681 (0.496) & -0.901 (0.367) \\
		$\text{ES}_{95}$--$\text{EXP}_{95}$  & -2.059 (0.270) & -2.012 (0.291) & 102.289 (0.010) & 0.659 (0.510) & 0.220 (0.826) \\
		$\text{ES}_{99}$--$\text{EXP}_{95}$  & -0.834 (0.808) & -0.784 (0.823) & 83.336 (0.010) & 1.216 (0.224) & 0.789 (0.430) \\
		\bottomrule
	\end{tabular}
	\begin{minipage}{\textwidth}
		\vspace{1ex}
		\footnotesize Test statistics are reported with $p$-values in parentheses. ADF, PP, KPSS, and Variance Ratio (VR) tests are performed on cumulative portfolio returns $P_t^{\alpha-\beta}$. ADF and PP test $H_0$ of a unit root vs. trend-stationarity. KPSS tests $H_0$ of trend-stationarity. VR tests $H_0$ of a random walk with heteroskedasticity robustness. Student's $t$-test is performed on daily returns $r_t^{\alpha-\beta}$, testing $H_0: \mu = 0$ (zero mean excess return).
	\end{minipage}
\end{table}

\end{document}